\documentclass[10pt,a4paper]{article}
\usepackage[margin=0.80in]{geometry}
\usepackage{amsmath,amssymb,mathrsfs,bm,graphicx,booktabs,array,xcolor,placeins}
\usepackage[T1]{fontenc}
\usepackage{mathptmx}
\usepackage{microtype}
\usepackage[labelsep=period]{caption}

\usepackage[
 backend=biber,
 style=numeric-comp,
 sorting=none,
 giveninits=true,
 maxbibnames=99,
 doi=true,
 eprint=true,
 url=false,
 isbn=false
]{biblatex}
\AtBeginBibliography{\setlength{\itemsep}{-3.5pt}\setlength{\parsep}{0pt}}
\DeclareNameAlias{sortname}{given-family}
\DeclareFieldFormat{doi}{\href{https://doi.org/#1}{#1}}
\DeclareFieldFormat{eprint}{\href{https://arxiv.org/abs/#1}{#1}}
\usepackage{hyperref}

\hypersetup{colorlinks=true,linkcolor=blue,citecolor=blue,urlcolor=blue}
\graphicspath{{figures/}}
\newcommand{\mpl}{M_{\rm Pl}}
\newcommand{\dd}{\mathrm d}
\newcommand{\nn}{\mathcal N}
\newcommand{\Pz}{\mathcal P_\zeta}
\newcommand{\Rfs}{\mathcal R_{\rm fs}}
\newcommand{\vphi}{\varphi}
\newcommand{\figref}[1]{\hyperref[#1]{Fig.~\ref*{#1}}}
\newcommand{\secref}[1]{\hyperref[#1]{Sec.~\ref*{#1}}}
\newcommand{\tabref}[1]{\hyperref[#1]{Table~\ref*{#1}}}
\newcommand{\eqnref}[1]{\hyperref[#1]{Eq.~\ref*{#1}}}
\title{Angular destabilization in dilaton and axion inflation\ from two $SU(N)$ gluodynamics}

\author{Pirzada$^{1,2}$, Haotian Huangfu$^{1,2}$, and Tianjun Li$^{3}$\\[0.7ex]
\parbox{0.94\textwidth}{\centering\small
$^{1}$ CAS Key Laboratory of Theoretical Physics, Institute of Theoretical Physics,\\
Chinese Academy of Sciences, Beijing 100190, China\\[0.25ex]
$^{2}$ School of Physical Sciences, University of Chinese Academy of Sciences,\\
No. 19A Yuquan Road, Beijing 100049, China\\[0.25ex]
$^{3}$ School of Physics, Henan Normal University, Xinxiang 453007, China}}

\date{}
\begin{document}
\maketitle
\begin{abstract}
We study the generation of a localized transverse instability during dilaton and axion inflation from the effective gluodynamics of two confining $SU(N)$ gauge sectors. Existing multifield treatments prescribe arbitrary transverse mass profiles that remain disconnected from microscopic gauge dynamics. We anchor this phenomenological input by extracting the exact instability directly from the effective non-perturbative vacuum structure of the confining sectors. Heavy fermion decoupling produces representation dependent susceptibility powers and neutral meson alignment converts the resulting confining scales into a periodic vacuum energy. Strict convexity in $\cos\theta$ forces a continuous pair of displaced angular minima at the symmetric crossing. A closed slope identity then relates the growth rate directly to beta function differences and finite gluonic susceptibility. The resulting angular trough carries a finite radial curvature jump alongside a divergent induced kinetic coefficient. This specific geometric contrast forces the coupled field dynamics to retain angular inertia and consequently produces delayed entropy growth followed by curvature conversion. Observable trajectories for the scalar tilt and tensor ratio along with a conditional spatial map separating single point curvature statistics from collapse profiles follow directly from this representation content. This unified construction recasts the search for primordial black holes and gravitational waves from a phenomenological parameter scan into a direct test of effective non-perturbative gauge sector properties.
\end{abstract}

\section{Introduction}
Connecting the microphysics active during inflation to the statistics of curvature perturbations remains a central challenge. Cosmic microwave background (CMB) observations constrain a nearly scale invariant spectrum over the observed large scale window \cite{PlanckInflation,BICEPKeck,Balkenhol2025}. The shorter wavelengths probed by an amplified band lie outside this window and can source primordial black holes and gravitational waves \cite{PrimordialPBHReview,PBHDMReview,ExtendedPBH,AnandaTensor,BaumannTensor}. Interpreting these consequences requires more than the peak amplitude. Primordial-black-hole formation depends on the spatial collapse profile, whereas scalar-induced gravitational waves probe the scalar four-point function. The identity of the amplified degree of freedom and its nonlinear response therefore carry information that the scalar peak height alone cannot provide.

In models with a single inflaton a flat potential region reduces the background velocity and permits curvature growth outside the horizon \cite{InflectionPBH,BallesterosTaoso2018}. The incoming velocity then controls residence time and overshoot \cite{USRBreakdown,SteepestGrowth}. Once the linear response grows large the nonlinear expansion can alter the probability tail \cite{AtalGermani,NonperturbativeStep}. The interaction responsible for the linear peak therefore also governs the nonlinear conversion map. Yet an enhanced two-point function does not by itself reveal how that interaction shapes the nonlinear tail. We therefore follow the linear amplification and the subsequent conversion within the same vacuum functional, allowing us to test whether one microscopic mechanism accounts for both.

Multifield inflation permits transverse amplification and entropy conversion through mechanisms including hybrid waterfall mass evolution alongside rapid bending and geometrical destabilization \cite{Gordon2001,WandsConservation,HybridInflation,MildWaterfall,Palma2020,Fumagalli2020,Braglia2020,RenauxPetel2016,Pi:2026uxd,Hyperinflation,Sidetracked,RapidTurn}. Although these mechanisms differ dynamically, many implementations specify the transverse mass profile independently of its microscopic origin. The instability then enters as a free function whose shape and amplitude remain unconstrained by the underlying gauge theory. For an angular field coupled to confining sectors, we instead require the gauge representations and decoupling history to determine the transverse mass, the global periodic vacuum and the radial force within one action. A prescribed time-dependent angular mass, or a cosine chosen only for convenience, cannot establish that connection and leaves the amplified band and its nonlinear consequences detached from their microscopic origin. We derive the angular curvature and vacuum branches and radial contribution from meson alignment and gauge matching and then evolve the coupled system without an independent angular profile.

Effective $SU(N)$ gluodynamics provides the microscopic framework for establishing this connection. The trace anomaly motivates a logarithmic dilaton potential \cite{MigdalShifman1982} and nonminimal gravitational coupling produces a radial plateau \cite{HiggsInflation,PirzadaDilaton2026}. These two structures define the radial background on which the angular instability develops. The microscopic chain is restrictive. Heavy representations alter the beta functions, threshold matching converts their dilaton-dependent masses into powers of the confinement scales, and chiral alignment turns those scales into a periodic vacuum energy. The same matching therefore fixes both the susceptibility exponents and the radial vacuum contribution before we solve the cosmological evolution. Hyperbolic dilaton and axion inflation relates a transition instability to the negative curvature scale \cite{KalloshLinde2022,AlphaAttractors} whereas dilaton flattened axion inflation integrates out a heavy trace mode and obtains a Lambert $W$ potential with a modified kinetic factor \cite{PirzadaAxion2026}. Here we keep the potential Hessian, the meson-screened curvature and the field-space contribution to the entropy mass explicit. This separation lets us identify which term actually drives the amplification and trace it to the gauge representations and matching exponents. The mass hierarchy and controlled time variation \cite{HeavyEFT} become critical when the angular restoring force approaches zero.

We consider an explicit $SU(N_1)\times SU(N_2)$ matter construction with anomaly charges one and two and a relative gauge angle near $\pi$. Heavy fermion masses proportional to the dilaton modify the confining scales and light quark vacuum alignment generates the periodic angular energy \cite{ChiralAxion,DVV1980,CPVacuum}. Independent ultraviolet transmutation scales permit unequal susceptibility powers. By contrast, universal compensator scaling preserves the ratio of the two susceptibilities. This distinction is decisive because a changing susceptibility ratio can drive the two sectors through the angular stability condition as the dilaton rolls. Large $N$ branches and topological cumulants constrain gauge vacuum functions beyond the leading cosine \cite{WittenTheta,ThetaAnomaly,Bonati2016}. The susceptibility at the origin alone therefore cannot determine the curvature near $\pi$. To grasp the instability, we must retain the full angular vacuum function and its radial contribution. We retain the complete leading chiral functional and its radial vacuum terms with the nonperturbative amplitudes treated as matching coefficients. The two-sector construction then lets us test whether a microscopic gauge response can generate a localized cosmological feature without destroying the radial plateau.

Our analysis connects the global vacuum structure not only to the location of the instability but also to its rate of onset. In the leading chiral regime, strict convexity in $\cos\theta$ establishes the continuous emergence of a unique pair of displaced minima and excludes an earlier exchange with a separated metastable branch. When we retain finite gluonic susceptibility, the screened curvature exponents can reverse the local crossing direction even though the critical quartic remains positive. A less immediate consequence appears when we follow the angular minimum. Its induced kinetic coefficient diverges, whereas the relaxed radial curvature changes by only a finite amount. The two limits therefore behave differently. The potential reduction remains finite, but the kinetic cost of tracking the minimum becomes singular. The full dynamics must retain angular inertia, and a single-field reduction fails at the crossing. The background consequently separates entropy amplification from curvature conversion. The former develops during the delayed departure, while the latter occurs only when the trajectory bends.

We then use the resulting expansion map to examine the nonlinear statistical response \cite{SasakiStewart,DeltaN,VernizziWands,CovariantBispectrum}. We calculate the angular field and velocity covariance and derive the noise projected onto the growing direction. Importantly, the transition from heavy oscillations to a correlated growing pair changes the stochastic source itself, so a light-field noise prescription no longer captures the relevant phase-space correlations \cite{StochasticPBH,StochasticTails,QuantumTail,Mishra2023}. When we evolve an earlier Gaussian band along both outgoing branches, the nonlinear map suppresses the curvature variance. Spatial refinement, however, continues to resolve sharper gradients near the branch boundary. Because compaction depends on gradients and profile shape \cite{CompactionGR,Young2019,NonGaussianCompaction}, this result separates homogeneous conversion from the spatial information needed to assess collapse. Finally, the horizon mass and the conditional tensor response connect the amplification scale to the subsequent radiation era. We also use the existing Yukawa interactions to estimate decay amplitudes and test whether the required radiation history is compatible with the chosen pivot assignment.

Taken together, these results show how gauge representations and matching exponents determine not only the amplified band but also the subsequent nonlinear conversion and conditional gravitational-wave response within one effective action.

We organize the paper as follows. Section 2 develops the effective action and gauge matching. Sections 3 and 4 establish the angular transition and follow its dynamical response. Section 5 presents the linear spectra, while Section 6 examines nonlinear conversion and spatial structure. Section 7 then evaluates the conditional radiation-era tensor response.

\section{Effective action and gauge sector matching}\label{sec:action}
\subsection{The radial trace sector}
We adopt natural units and a mostly plus metric signature. The Jordan frame action takes the form
\begin{align}
 S_J&=\int\dd^4x\sqrt{-g_J}\left[\frac{F(\phi)}2R_J-\frac12(\partial\phi)^2-\frac{f_a^2}2(\partial\theta)^2-V_J(\phi,\theta)\right],\label{eq:Jordan}\\
 F&=\mpl^2+\xi\phi^2,\qquad V_J=V_d+V_{\rm gauge}.
\end{align}
Here $\phi$ is the radial dilaton, $\theta$ the compact angle, $f_a$ its decay constant and $\xi$ the nonminimal coupling. The subscripts $J,E$ denote Jordan and Einstein frames respectively.

In the one scalar, leading derivative Migdal and Shifman description \cite{MigdalShifman1982,PirzadaDilaton2026}, canonical normalization follows from
\begin{equation}
 \mathcal L_X=-\frac{|e_{\rm vac}|}{2m^2}e^{X/2}(\partial X)^2-|e_{\rm vac}|(X-1)e^X,
 \qquad \phi=\mu e^{X/4},\qquad \mu=\frac{4\sqrt{|e_{\rm vac}|}}m.
\end{equation}
Here $X$ is the logarithmic trace field, $|e_{\rm vac}|$ the vacuum energy magnitude and $m$ the trace mode mass parameter. Since $\partial X=4\partial\phi/\phi$, the kinetic term becomes $-\tfrac12(\partial\phi)^2$. The resulting radial potential, including the allowed quartic and constant terms, is
\begin{equation}
 V_d=\frac{\lambda_d}{4}\phi^4+A\phi^4\left(\ln\frac\phi\mu-\frac14\right)+V_0,
 \qquad A=\frac{4|e_{\rm vac}|}{\mu^4}=\frac{m^4}{64|e_{\rm vac}|}.\label{eq:radial}
\end{equation}
The coefficients $\lambda_d$ and $V_0$ are the independent quartic coupling and vacuum constant. The improved potential trace obeys $4V_d-\phi V_d'=-A\phi^4+4V_0$. As a result, the quartic contribution cancels identically. We thus recover the anomalous logarithm while retaining independent quartic and gravitational couplings in the leading derivative effective action. This logarithmic term is the direct macroscopic manifestation of the quantum breaking of scale invariance
by the confining gauge sector.   

The radial stationary point is $\phi_v=\mu\exp[-\lambda_d/(4A)]$, with $V_d''(\phi_v)=4A\phi_v^2$. For the small ratio $A/\lambda_d$ used below, the formal minimum lies outside the heavy fermion decoupling regime. Our inflationary solution uses $V_0=0$ over its stated field interval.

\subsection{Fermion decoupling and susceptibility scaling}
The running of the gauge coupling acts as the primary engine translating microscopic gauge dynamics into macroscopic field dependent scales during inflation. For a gauge coupling obeying $\dd g/\dd\ln Q_{\rm RG}=-bg^3/(16\pi^2)$, where $Q_{\rm RG}$ is the renormalization scale, continuity at a heavy fermion mass $M$ gives
\begin{equation}
 \Lambda_L^{b_L}=M^{b_L-b_H}\Lambda_H^{b_H}.\label{eq:match}
\end{equation}
The pairs $(b_H,\Lambda_H)$ and $(b_L,\Lambda_L)$ refer to the theories above and below $M$. For sector $i$ of rank $N_i$, $T(R)$ is the Dynkin index of representation $R$. Heavy and light flavours carry indices $h,\ell$. For Dirac fermions, $\Delta b_i=\frac43\sum_hT(R_{ih})$ and $b_{L,i}=\frac{11}3N_i-\frac43\sum_\ell T(R_{i\ell})$. With masses $M_{ih}=y_{ih}\phi$ and constant Peccei Quinn (PQ) fermion masses, sequential matching gives
\begin{equation}
 \Lambda_{L,i}^{b_{L,i}}=\Lambda_{{\rm UV},i}^{b_{{\rm UV},i}}
 C_{{\rm PQ},i}\prod_h M_{ih}^{\Delta b_{ih}},\qquad
 C_{{\rm PQ},i}=\prod_b M_{{\rm PQ},ib}^{4T(R_{ib})/3}.
 \label{eq:fullmatching}
\end{equation}
Here $\Delta b_{ih}=4T(R_{ih})/3$ and UV denotes the theory above all fermion masses. In accordance with one-loop matching, the powers sum to $b_{L,i}-b_{{\rm UV},i}$. The dilaton $\phi$ therefore acts as an order parameter for the gauge sectors. Their confinement scales are not fixed background inputs but evolve with the inflaton through the heavy thresholds. We work at leading logarithmic order, with constant Yukawa couplings and ultraviolet scales. For light masses $m_{ui},m_{di}\propto\phi$, the condensate magnitude $\Sigma_i$ and gluonic susceptibility $\tau_i$ scale as $\Lambda_{L,i}^3$ and $\Lambda_{L,i}^4$, giving
\begin{equation}
 \chi_i=\bar\chi_i(\phi/\mu)^{p_i},\quad
 p_i=1+\frac{3\Delta b_i}{b_{L,i}},\qquad
 p_{A,i}=\frac{4\Delta b_i}{b_{L,i}},\quad \tau_i\propto\phi^{p_{A,i}}.\label{eq:power}
\end{equation}
These power laws carry the microscopic representation dependence into the inflationary potential. They fix how rapidly each sector changes as the dilaton rolls, rather than merely setting the overall height of the angular potential. Here $\chi_i=\Sigma_i m_{ui}m_{di}/(m_{ui}+m_{di})$ denotes the leading chiral susceptibility. The amplitude $\bar\chi_i=\chi_i(\mu)$ contains Yukawa couplings, condensates and transmutation scales. Ultimately this chiral susceptibility sources the periodic angular potential that drives the transverse instability. With $H$ the Hubble rate and a dot denoting Einstein cosmic time, a microscopic decoupling regime has $M\gg\Lambda_L,H$ and $|\dot M|/M^2\ll1$.

For a single decoupling mass and general ultraviolet boundary conditions,
\begin{equation}
 \frac{\dd\ln\Lambda_L}{\dd\ln\phi}
 =\frac{b_L-b_H}{b_L}\frac{\dd\ln M}{\dd\ln\phi}
 +\frac{b_H}{b_L}\frac{\dd\ln\Lambda_H}{\dd\ln\phi}.
 \label{eq:generalp}
\end{equation}
Equation~\eqnref{eq:generalp} separates two sources of scale dependence. The first comes from the dilaton-dependent heavy masses, while the second is inherited from the ultraviolet boundary condition. To see why the ultraviolet boundary condition matters, consider universal compensator scaling, $M\propto m_\ell\propto\Lambda_H\propto\phi$. It gives $\chi,\tau\propto\phi^4$ and keeps the intersector ratios constant, so the two sectors cannot generate a relative angular instability through their changing radial weights. Independent ultraviolet scales remove this restriction and allow the different matter representations to change the relative angular forces as $\phi$ evolves. The trace anomaly thus fixes the radial logarithm, whereas the ultraviolet boundary conditions and matter representations determine the relative gauge evolution that drives the angular bifurcation.

\subsection{Anomaly charges and the gauge vacuum functional}
We define the gauge vacuum through its Euclidean partition function
\begin{equation}
 E_i(\vartheta,\phi)=-\lim_{\mathcal V_4\to\infty}\frac{\ln Z_i(\vartheta,\phi)}{\mathcal V_4},\qquad
 Z_i=\sum_{\mathsf Q\in\mathbb Z}e^{i\mathsf Q\vartheta}Z_{i,\mathsf Q}(\phi),\qquad
 \chi_i^{\rm phys}=E_{i,\vartheta\vartheta}(0,\phi).\label{eq:vacuumZ}
\end{equation}
Here $\mathcal V_4$ is the Euclidean four volume and $Z_{i,\mathsf Q}$ is the partition function at integer topological charge $\mathsf Q$. Integer anomaly coefficients yield $\vartheta_i=q_i\theta+\delta_i$. An explicit matter assignment employs a PQ scalar $S=(f_a+s)e^{i\theta}/\sqrt2$ alongside PQ neutral Dirac fermions $Q_{ia}$ and chiral PQ fermions $\Psi_{ib}$ with Yukawa interactions
\begin{equation}
 \mathcal L_Y=-\sum_{i,a}y_{ia}\phi\,\bar Q_{iaL}Q_{iaR}
 -\sum_{i,b}z_{ib}S\,\bar\Psi_{ibL}\Psi_{ibR}+\mathrm{h.c.}\label{eq:microYukawa}
\end{equation}
The field $s$ represents the PQ radial excitation while $y_{ia}$ and $z_{ib}$ are Yukawa couplings and $L$ and $R$ denote fermion chirality. The PQ charges satisfy $X_S=X_{\Psi_L}-X_{\Psi_R}=1$. One fundamental $\Psi$ in sector 1 and two in sector 2 yield $q_i=\sum_b2T(R_b)(X_{bL}-X_{bR})=(1,2)$ with $T(\mathbf N)=1/2$. \tabref{tab:matter} presents the $SU(3)\times SU(3)$ specialization. The heavy adjoint representation has index $T({\rm adj})=3$ compared with $T(\mathbf3)=1/2$. Both ultraviolet sectors remain asymptotically free. PQ masses are independent of $\phi$ and enter the matching normalizations. Consequently, the specific anomaly charges dictate the relative periodicities of the two gauge sectors. This relative periodicity allows the two confining scales to interfere and generate a localized instability as the dilaton evolves.

\begin{table}[!htbp]
\centering
\caption{Matter content and exact leading logarithmic exponents. The two light Dirac flavours in each sector give $b_L=29/3$. The PQ multiplicity determines the anomaly charge.}
\label{tab:matter}
\begin{tabular}{lcc}
\toprule
Quantity & Sector 1 & Sector 2\\
\midrule
Heavy Dirac matter & $2$ adjoints & $3$ fundamentals\\
Light Dirac matter & $2$ fundamentals & $2$ fundamentals\\
PQ Dirac matter & $1$ fundamental & $2$ fundamentals\\
$q_i$ & $1$ & $2$\\
$b_{{\rm UV},i}$ & $1$ & $19/3$\\
$\Delta b_i$ & $8$ & $2$\\
$p_i$ & $101/29$ & $47/29$\\
$p_{A,i}$ & $96/29$ & $24/29$\\
\bottomrule
\end{tabular}
\end{table}

For microscopic vacuum angles $\bar\vartheta_i$ the invariant relative phase after an angular shift is $\bar\vartheta_2-2\bar\vartheta_1=\pi+\delta$. Real remaining couplings with $\delta=0$ restore charge conjugation and parity in the action. Charge conjugation and parity also permit a relative phase zero. We specify the $\pi$ branch as part of the model. Small $\delta$ acts as a charge conjugation and parity odd spurion with its magnitude serving as an independent parameter. A dilute instanton gas generates a cosine in a semiclassical regime \cite{InstantonFunctional}. Confining vacuum branches and higher cumulants exhibit different angular dependence \cite{WittenTheta,ThetaAnomaly,Bonati2016}. The chiral functional below governs our confining construction.

For the general vacuum functions we write
\begin{equation}
 V_{\rm gauge}=\sum_i\big[E_i(0,\phi)+\chi_i^{\rm phys}(\phi)\mathcal E_i(q_i\theta+\delta_i)\big],\qquad
 \mathcal E_i(0)=0,\quad\mathcal E_i''(0)=1.\label{eq:generalE}
\end{equation}
The radial force includes $\partial_\phi E_i(0,\phi)$. Importantly, an angular independent function of $\phi$ remains a physical radial contribution even after the angular minimum has been subtracted. We keep the vacuum energy matching separate from the angular normalization.

\subsection{Chiral matching and the single cosmological action}
In the combined chiral and large $N$ expansion the anomalous Ward identity yields the vacuum functional \cite{DVV1980,CPVacuum}
\begin{equation}
 E_i(\vartheta,\phi)=E_{{\rm inv},i}(\phi)+
 \min_{\alpha_u,\alpha_d,n\in\mathbb Z}
 \left[-\sum_{\ell=u,d}\mu_{i\ell}\cos\alpha_\ell+
 \frac{\tau_i}{2}(\vartheta-\alpha_u-\alpha_d+2\pi n)^2\right],
 \quad \mu_{i\ell}=\Sigma_i m_{i\ell}.\label{eq:finiteanomaly}
\end{equation}
The neutral meson phases are $\alpha_u$ and $\alpha_d$ while $n$ labels periodic branches. Eliminating an auxiliary topological density $q_{\rm top}$ from $q_{\rm top}^2/(2\tau_i)-iq_{\rm top}(\vartheta-\alpha_u-\alpha_d)$ yields the anomaly term \cite{DVV1980,CPVacuum}. The chirally invariant energy scales as $E_{{\rm inv},i}=-B_i(\phi/\mu)^{p_{A,i}}$ at the common logarithmic order with independent matched coefficients $B_i$. The anomaly and renormalization group fix the functional structure and its exponents, whereas the condensates, the coefficients $B_i$ and the transmutation scales enter as Wilsonian matching data. Lattice susceptibility measurements constrain the gluonic coefficient in a specified scale convention \cite{Ce2016}, but they do not fix the chirally invariant gravitational vacuum energy.

For the cosmological evolution, we retain the physical pseudo-Goldstone modes at leading order in $\chi_i/\tau_i$ and require the mesons to remain heavier than both $H$ and the bending rate. The anomaly then enforces $\alpha_u+\alpha_d=\vartheta$ modulo $2\pi$. For positive unequal quark masses neutral meson minimization yields \cite{ChiralAxion}
\begin{align}
 V_\chi(\alpha,\vartheta)&=-\Sigma\big[m_u\cos(\alpha-\vartheta/2)+m_d\cos(\alpha+\vartheta/2)\big],\\
 E_\chi(\vartheta)&=-\Sigma\sqrt{m_u^2+m_d^2+2m_um_d\cos\vartheta},\qquad
 \chi=\Sigma\frac{m_um_d}{m_u+m_d}.\label{eq:chiralvac}
\end{align}
Here $\alpha$ is a neutral meson alignment coordinate after an axial rotation. Maximizing $C_1\cos\alpha+C_2\sin\alpha$ with $C_1=\Sigma(m_u+m_d)\cos(\vartheta/2)$ and $C_2=\Sigma(m_u-m_d)\sin(\vartheta/2)$ yields $\sqrt{C_1^2+C_2^2}$. Defining $\kappa=4m_um_d/(m_u+m_d)^2$ we obtain the full angular function
\begin{equation}
 \mathcal E_\kappa(\vartheta)=\frac4\kappa\left[1-\sqrt{1-\kappa\sin^2(\vartheta/2)}\right],\qquad
 E_\chi(0)=-\frac{4\chi}{\kappa}.\label{eq:chiralE}
\end{equation}
The ratio $0<\kappa<1$ measures the quark-mass asymmetry. In the limit $m_u/m_d\to0$, the angular function approaches $1-\cos\vartheta$ with controlled chiral corrections. At the opposite limit of degenerate masses, meson alignment produces a cusp at $\vartheta=\pi$. This contrast makes the meson hierarchy essential. We may integrate out the meson only while its mass exceeds the inflationary and bending scales throughout the angular interval.

The chiral vacuum also contributes to the radial energy that drives inflation. At the symmetric crossing derived below, where $\chi_1=4\chi_2/s_2$ and $s_2=\sqrt{1-\kappa_2}$, the full quark contribution is
\begin{equation}
 E_{\chi,c}=-\frac{16\chi_2}{\kappa_1s_2}-\frac{4\chi_2s_2}{\kappa_2}.
 \label{eq:chiralradial}
\end{equation}
For equal $\kappa_i=\kappa$ and $\eta=\chi_2/V_d$ the positivity of $V_d+E_{\chi,c}$ requires
\begin{equation}
 \eta<\frac{\kappa\sqrt{1-\kappa}}{4(5-\kappa)}\leq0.0223.
 \label{eq:chiralpositive}
\end{equation}
The upper bound occurs at $\kappa=(15-\sqrt{185})/2$. This bound applies to the quark contribution before we add the invariant vacuum terms. It also exposes a limitation of replacing the chiral function by a cosine. At fixed susceptibility, that limit retains a divergent negative quark vacuum term, so matching only the angular shape would change the radial dynamics. We therefore use the single Jordan-frame potential
\begin{equation}
 V_J=V_d-\sum_{i=1}^2\left[
 B_i(\phi/\mu)^{p_{A,i}}+\frac{4\chi_i(\phi)}{\kappa_i}
 \sqrt{1-\kappa_i\sin^2\!\frac{q_i\theta+\delta_i}{2}}\right],
 \quad(\delta_1,\delta_2)=(0,\pi+\delta).
 \label{eq:matchedaction}
\end{equation}
Accordingly, the background and perturbations follow from \eqnref{eq:matchedaction}. Its additional trace is $\sum_i[(4-p_{A,i})E_{{\rm inv},i}+(4-p_i)E_{\chi,i}]$. Retaining the radial gauge force alongside the dilaton logarithm preserves the vacuum matching in the cosmological dynamics.

Here $B_i>0$ is the matched coefficient of the chirally invariant vacuum energy in sector $i$. The parameters $\delta_i$ are the invariant angular phases. The symbols $M_h$ and $m_\ell$ below denote representative heavy and light fermion masses.

Meson elimination also induces a kinetic correction. For neutral phases $\alpha_u+\alpha_d=\vartheta$ the leading chiral kinetic term yields
\begin{equation}
 \Delta G_{\theta\theta}^{J}=\frac12\sum_i f_{\pi i}^2 q_i^2
 \left[(\alpha'_{ui})^2+(1-\alpha'_{ui})^2\right],\qquad
 \alpha'_{ui}=\frac{m_{di}^2+m_{ui}m_{di}\cos\vartheta_i}
 {m_{ui}^2+m_{di}^2+2m_{ui}m_{di}\cos\vartheta_i}.
 \label{eq:mesonmetric}
\end{equation}
Here $f_{\pi i}$ is the meson decay constant and the prime denotes $\partial/\partial\vartheta_i$. At fixed quark mass ratios the phases have no radial derivative. We retain the leading action in the common hierarchy $M_h\gg\Lambda_L$ and $m_\ell\ll\Lambda_L$ and $m_{\rm meson}\gg H$ and $\Omega$ and $\chi_i/\tau_i\ll1$ and $\Delta G_{\theta\theta}^{J}\ll f_a^2$ with $m_{\rm meson}$ denoting the light neutral meson mass scale. Condensates and decay constants and matching amplitudes characterize its microscopic realization. \eqnref{eq:finiteanomaly} and \eqnref{eq:mesonmetric} identify the corrections when either hierarchy becomes marginal.

\section{Angular stability and bifurcation}\label{sec:stability}
\subsection{Global minima of the chiral angular potential}
To identify the origin of the angular instability, we first analyze the chiral vacuum globally rather than infer stability from a local mass alone. We consider charge conjugation and parity even vacuum functions with a relative phase $\pi$. Expanding the potential around the symmetric point yields a quadratic term and a quartic term.
\begin{equation}
 \mathfrak a=\chi_1^{\rm phys}+4\chi_2^{\rm phys}\mathcal E_2''(\pi),\qquad
 \mathfrak b=\frac{\chi_1^{\rm phys}\mathcal E_1''''(0)+16\chi_2^{\rm phys}\mathcal E_2''''(\pi)}6.\label{eq:generalbif}
\end{equation}
Here $V_c$ is the angularly symmetric value at fixed $\phi$ while $\mathfrak a$ and $\mathfrak b$ are the quadratic and quartic Taylor coefficients. A positive $\mathfrak b$ permits a continuous local bifurcation at $\mathfrak a=0$, but this local test alone does not determine the global vacuum. We establish the stronger result in the leading chiral limit, where the physical susceptibilities equal the chiral ones. At fixed $\phi$, we set $x=\cos\theta$ and define $A_x=1-\kappa_1/2+\kappa_1x/2$ and $B_x=1-\kappa_2x^2$. Removing only the $\theta$ independent terms for the angular minimization gives
\begin{align}
 \mathcal W(x)&=\frac{4\chi_1}{\kappa_1}(1-\sqrt{A_x})+
 \frac{4\chi_2}{\kappa_2}(1-\sqrt{B_x}),\\
 \mathcal W_x&=-\frac{\chi_1}{\sqrt{A_x}}+\frac{4\chi_2x}{\sqrt{B_x}},\qquad
 \mathcal W_{xx}=\frac{\chi_1\kappa_1}{4A_x^{3/2}}+\frac{4\chi_2}{B_x^{3/2}}>0.
 \label{eq:globalconvex}
\end{align}
The inequality holds over the full interval $-1\leq x\leq1$ for $\chi_i>0$ and $0<\kappa_i<1$. Because $\mathcal W_x(0)<0$ and $\mathcal W_x$ increases strictly, its value at $x=1$ alone determines the global vacuum. With $r_\chi=\chi_1/(4\chi_2)$ and $s_2=\sqrt{1-\kappa_2}$ the minimum is $x=1$ for $r_\chi\geq s_2^{-1}$. Consequently, for $0<r_\chi<s_2^{-1}$ exactly one root $x_v\in(0,1)$ exists and gives the two degenerate global minima $\theta_v=\pm\arccos x_v$ satisfying
\begin{equation}
 r_\chi=x_v\sqrt{\frac{A_{x_v}}{B_{x_v}}},\qquad
 V_{,\theta\theta}(\theta_v)=(1-x_v^2)\mathcal W_{xx}(x_v)>0,\qquad
 \frac{\dd\ln r_\chi}{\dd\ln x_v}=\frac1{B_{x_v}}+\frac{\kappa_1x_v}{4A_{x_v}}>0.
 \label{eq:globalbranches}
\end{equation}
These statements exhaust the angular minima modulo $2\pi$. The interior minimum approaches $x=1$ continuously at the crossing. Convexity also excludes an earlier exchange with a separated metastable minimum. Expansion of $x=\cos\theta$ then yields
\begin{equation}
 \left.r_\chi\right|_c=s_2^{-1},\qquad
 \mathfrak b_c=\frac12\mathcal W_{xx}(1)\big|_c
 =\frac{2\chi_2}{s_2}\left(\frac1{1-\kappa_2}+\frac{\kappa_1}{4}\right)>0.
 \label{eq:chiralbif}
\end{equation}
Thus the positive quartic and the global branch structure follow from the common vacuum alignment potential. At fixed light quark mass ratios dilaton evolution changes $r_\chi$ and moves the pair of minima monotonically. In single sector studies changes of the quark masses and Yang Mills susceptibility can instead approach a meson critical surface \cite{CPVacuum}. Our result assumes meson decoupling and leading chiral order throughout. For power law susceptibilities the critical field is
\begin{equation}
 \frac{\phi_c}{\mu}=\left(\frac{4\bar\chi_2}{s_2\bar\chi_1}\right)^{1/(p_1-p_2)},\qquad
 \frac{\partial\ln\phi_c}{\partial\ln s_2}=-\frac1{p_1-p_2}.\label{eq:shapeclock}
\end{equation}
The mass ratio changes the instability field even at fixed susceptibility normalizations. The singular limit $s_2\to0$ approaches a cusp where retaining the meson dynamics becomes essential \cite{ChiralAxion,CPVacuum}.

\subsection{Finite gluonic susceptibility and the instability slope}
We next restore the finite gluonic susceptibility and test how it changes the angular stability criterion. The quark-mass asymmetries and the ratio of chiral to gluonic susceptibility enter the meson Hessian through the quark mass matrix and the gluonic screening term. On the charge-conjugation-and-parity-conserving branch, the determinant of this Hessian fixes local stability. We then eliminate the meson response with the Schur complement and obtain the screened curvatures at the symmetric and antisymmetric points.
\begin{equation}
 K_{0i}=E_i''(0)=\frac{\chi_i}{1+t_i},\qquad
 K_{\pi i}=-E_i''(\pi)=\frac{\chi_i}{s_i-t_i},\qquad
 E_i''=\left(\tau_i^{-1}+\sum_\ell D_{\ell\ell}^{-1}\right)^{-1}.
 \label{eq:finitecurvatures}
\end{equation}
The critical surface where the susceptibility ratio equals the mass asymmetry coincides with a massless meson in the chiral effective theory. We restrict our analysis to the stable side of this critical surface where a meson hierarchy is maintained. The explicit dependence of the susceptibility ratio on the dilaton field allows us to extract the logarithmic derivatives of the screened curvatures.
\begin{equation}
 P_{0i}=\frac{p_i+p_{A,i}t_i}{1+t_i},\qquad
 P_{\pi i}=\frac{s_ip_i-p_{A,i}t_i}{s_i-t_i}.
 \label{eq:screenedpowers}
\end{equation}
The difference between the screened curvatures of the two sectors controls the local bifurcation. Differentiating this difference at the crossing gives the instability slope
\begin{equation}
 \left.\frac{\dd \mathfrak a}{\dd\ln\phi}\right|_c
 =K_{01,c}(P_{01,c}-P_{\pi2,c}),\qquad
 \nu=-\frac{\mpl^4 K_{01,c}}{F_c^2G_{\theta\theta,c}H_c^2}
 (P_{01,c}-P_{\pi2,c})
 \left.\frac{\dd\ln\phi}{\dd N}\right|_c .
 \label{eq:gaugeslope}
\end{equation}
Here $\nu$ is the coefficient in the local growth equation derived below. The derivatives of the Weyl, metric and Hubble prefactors multiply the quadratic coefficient, which vanishes at the crossing, and therefore cancel. This cancellation is important. It leaves an exact slope identity that connects the microscopic gauge representations and meson screening directly to the macroscopic crossing rate. In the leading chiral limit, the screened powers reduce to the bare susceptibility exponents and the slope becomes proportional to the beta-function difference.

Notably, the critical quartic coefficient remains strictly positive even when the gluonic screening reverses the direction of the instability slope. Differentiating the stationary meson equations at the charge conjugation and parity conserving point yields exact relations for the fourth derivatives of the vacuum energy.
\begin{equation}
 \mathfrak b_c=\frac23K_{\pi2,c}(4R_{\pi2}-R_{01})>0,\quad
 R_{0i}=\frac{1+3s_i^2}{4(1+t_i)^3}\leq1,\quad
 R_{\pi i}=\frac{s_i(3+s_i^2)}{4(s_i-t_i)^3}\geq1.
 \label{eq:finitequartic}
\end{equation}
The dimensionless ratios bound the fourth derivatives relative to the screened curvatures throughout the allowed mass-asymmetry and screening domain. Substituting the microscopic exponents derived above shows that the difference in screened powers changes sign at a definite screening threshold. Meson screening can therefore reverse the local crossing direction without removing the positive quartic that stabilizes the bifurcation. The distinction in scope is important. Global convexity applies to the leading chiral potential, whereas the finite-anomaly identities describe the local screening corrections near the crossing.

\subsection{A finite CP phase}
A small charge conjugation and parity odd phase explicitly biases the angular departure and smooths the critical transition. Expanding the leading chiral action about the symmetric branch introduces a linear tilt term alongside the quadratic and quartic terms. The linear coefficient is directly proportional to the phase bias while the quadratic and quartic coefficients receive only higher order corrections. The leading stationary displacement and the corresponding restoring curvature at the displaced minimum are
\begin{equation}
 \theta_{\rm tr}\simeq(\mathfrak h/\mathfrak b)^{1/3},\qquad
 V_{,\theta\theta}(\theta_{\rm tr})\simeq3\mathfrak b^{1/3}\mathfrak h^{2/3}.\label{eq:static}
\end{equation}
The stationary displacement scales with the cube root of the phase bias and the restoring curvature scales with the two thirds power. A smaller phase bias consequently prolongs the cosmological interval during which the angular restoring force remains soft. The actual background trajectory follows the full coupled differential equations derived in the subsequent section.

\begin{figure}[!htbp]
\centering\includegraphics[width=4.6625in]{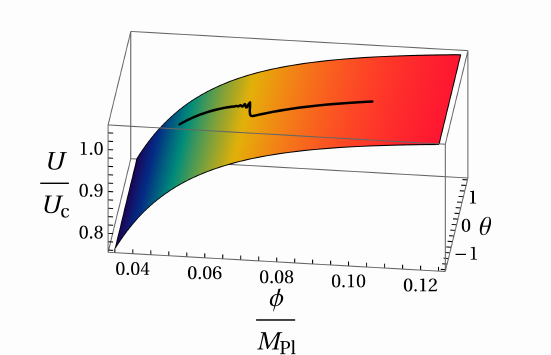}
\caption{Einstein frame potential $U(\phi,\theta)/U_c$, with $U_c=U(\phi_c,0)$, viewed from the front over an extended field range. The thin black curve is the solution of the coupled background equations on the potential surface. Radial evolution changes the relative angular forces. The trajectory remains close to the nearly symmetric branch before bending toward a displaced minimum. Surface color denotes potential height.}
\label{fig:potential}
\end{figure}

\figref{fig:potential} shows the coupled potential surface together with the numerically evolved trajectory. The front view makes the radial plateau and the localized angular departure visible at once.

\section{Covariant dynamics and delayed angular departure}\label{sec:dynamics}
\subsection{Geometry and equations of motion}
We transform to the Einstein frame with $g^E_{\mu\nu}=(F/\mpl^2)g^J_{\mu\nu}$ and obtain
\begin{equation}
 S_E=\int\dd^4x\sqrt{-g_E}\left[\frac{\mpl^2}2R_E-\frac12G_{IJ}\partial\vphi^I\partial\vphi^J-U\right],\qquad
 U=\frac{\mpl^4V_J}{F^2},\qquad \vphi^I=(\phi,\theta),
\end{equation}
where $G_{IJ}$ is the metric on the two dimensional scalar manifold and
\begin{equation}
 G_{\phi\phi}=\frac{\mpl^2}{F}+\frac{3\mpl^2F_{,\phi}^2}{2F^2},\qquad
 G_{\theta\theta}=\frac{\mpl^2f_a^2}{F},\qquad G_{\phi\theta}=0.\label{eq:metric}
\end{equation}
Accordingly, the conformal flattening of the radial potential is accompanied by a field dependent angular kinetic coefficient. The transverse restoring force consequently involves both the coordinate Hessian and the metric connection.

Field indices $I$ and $J$ are raised with $G^{IJ}$. Commas denote partial derivatives and semicolons denote metric covariant derivatives \cite{GongTanaka2011,TransportGuide}. Writing $E=G_{\phi\phi}$ and $L=G_{\theta\theta}$ with primes denoting $\partial_\phi$ the nonzero connections are $\Gamma^\phi_{\phi\phi}=E'/(2E)$ and $\Gamma^\phi_{\theta\theta}=-L'/(2E)$ and $\Gamma^\theta_{\phi\theta}=\Gamma^\theta_{\theta\phi}=L'/(2L)$. Their curvature is
\begin{align}
 \Rfs&=-\frac{L''-L'[E'/(2E)+L'/(2L)]}{EL}\\
 &=\frac{2\xi}{\mpl^2}\frac{1-\xi^2(1+6\xi)\phi^4/\mpl^4}{[1+\xi(1+6\xi)\phi^2/\mpl^2]^2}.\label{eq:Ricci}
\end{align}
At large field $\Rfs\to-2\xi/[(1+6\xi)\mpl^2]$ and approaches $-1/(3\mpl^2)$ at large $\xi$. The Jordan-frame action thus gives a negatively curved field space, which can contribute to destabilization. Its presence alone, however, does not identify the term that drives the instability along the actual trajectory.

For a spatially flat Friedmann Lemaitre Robertson Walker metric with scale factor $a(t)$ we have $H=\dot a/a$ and $D_tA^I=\dot A^I+\Gamma^I{}_{JK}\dot\vphi^J A^K$. Variation gives $D_t\dot\vphi^I+3H\dot\vphi^I+G^{IJ}U_{,J}=0$ and $3\mpl^2H^2=\tfrac12G_{IJ}\dot\vphi^I\dot\vphi^J+U$. With $N=\ln a$ and $v^I=\dd\vphi^I/\dd N$ and remaining expansion $\nn=N_{\rm end}-N$ these equations become
\begin{align}
 \epsilon&=\frac{G_{IJ}v^Iv^J}{2\mpl^2},\qquad H^2=\frac{U}{\mpl^2(3-\epsilon)},\\
 \frac{\dd v^I}{\dd N}&=-\Gamma^I_{JK}v^Jv^K-(3-\epsilon)\left(v^I+\mpl^2G^{IJ}\partial_J\ln U\right).\label{eq:bg}
\end{align}
Here $\epsilon=-\dot H/H^2$ and $D_N=H^{-1}D_t$. Inflation ends at $\epsilon=1$. Subscripts $c$ and $*$ and ${\rm end}$ denote the angular stability crossing and pivot exit and inflationary endpoint respectively.

We use the unit tangent $T^I=\dot\vphi^I/\dot\sigma$ with $\dot\sigma^2=G_{IJ}\dot\vphi^I\dot\vphi^J$ and a unit normal $S^I$. The projections are $U_{;s}=S^IU_{,I}$ and $U_{;ss}=S^IS^J\nabla_I\nabla_JU$ with $S_IT^I=0$ and $S_IS^I=1$. Normal projection gives $\Omega=|U_{;s}|/\dot\sigma$. The long wavelength entropy mass is
\begin{equation}
 m_s^2=U_{;ss}+3\Omega^2+\epsilon H^2\mpl^2\Rfs.\label{eq:entropy}
\end{equation}
The three terms have distinct physical roles. The potential Hessian sets the transverse restoring force, bending stabilizes the entropy mode, and the Ricci curvature of the scalar manifold contributes through $\Rfs$. Geometrical destabilization occurs when the negative-curvature contribution overcomes the stabilizing terms \cite{RenauxPetel2016}, whereas sustained rapid-turn attractors rely on a balance between the potential gradient and the centrifugal response \cite{Hyperinflation,Sidetracked,RapidTurn}. We evaluate all three contributions along the actual trajectory so that we can distinguish these mechanisms rather than infer the origin from the sign of the field-space curvature alone.

Before the bend a canonical radial coordinate $\varphi$ gives $\dd s^2\simeq\dd\varphi^2+f_\theta^2(\varphi)\dd\theta^2$ with $f_\theta\propto e^{-\varphi/(\sqrt6\mpl)}$. For a nearly radial slow roll trajectory
\begin{equation}
 U_{;ss}=\frac{U_{,\theta\theta}}{f_\theta^2}-\frac{U_{,\varphi}}{\sqrt6\mpl},\qquad
 \frac{m_s^2}{H^2}\simeq\frac{U_{,\theta\theta}}{f_\theta^2H^2}-\sqrt{3\epsilon}-\frac\epsilon3.\label{eq:prebend}
\end{equation}
Thus, the connection correction and the Riemann contribution advance the entropy mass crossing relative to the bare condition $\chi_1=4\chi_2/s_2$. We retain both contributions separately and use the full \eqnref{eq:entropy} throughout the bend to capture the exact geometric stabilization.

\subsection{Radial response along the angular minimum}
The global vacuum classification also tells us when a single-field reduction can fail. Along a smooth branch satisfying $U_{,\theta}(\phi,\theta_v)=0$, implicit differentiation and substitution into the kinetic action give
\begin{equation}
 \theta_v'=-\frac{U_{,\phi\theta}}{U_{,\theta\theta}},\qquad
 \frac{\dd^2U_v}{\dd\phi^2}=U_{,\phi\phi}-\frac{U_{,\phi\theta}^2}{U_{,\theta\theta}},\qquad
 G_v=G_{\phi\phi}+G_{\theta\theta}\frac{U_{,\phi\theta}^2}{U_{,\theta\theta}^2},
 \label{eq:troughidentities}
\end{equation}
where $U_v=U(\phi,\theta_v)$ and the prime in \eqnref{eq:troughidentities} denotes $\dd/\dd\phi$. Angular readjustment lowers the reduced potential curvature and adds kinetic cost. Both responses involve the common mixed derivative but with different inverse powers of the angular restoring curvature.

For $\delta=0$ we write $U=U(\phi,0)+\mathfrak a_E\theta^2/2+\mathfrak b_E\theta^4/4+\cdots$ with $(\mathfrak a_E,\mathfrak b_E)=\mpl^4(\mathfrak a,\mathfrak b)/F^2$. At the crossing $\mathfrak b_{E,c}>0$ and $\mathfrak a'_{E,c}=\mpl^4\chi_{1,c}(p_1-p_2)/(F_c^2\phi_c)>0$. On the broken side $\theta_v^2=-\mathfrak a_E/\mathfrak b_E+O(\mathfrak a_E^2)$ giving
\begin{equation}
 \left[U_v''-U_{,\phi\phi}(\phi,0)\right]_{\phi\to\phi_c^-}
 =-\frac{(\mathfrak a'_{E,c})^2}{2\mathfrak b_{E,c}},\qquad
 G_v-G_{\phi\phi}\sim
 \frac{G_{\theta\theta,c}\mathfrak a'_{E,c}}{4\mathfrak b_{E,c}(\phi_c-\phi)}.
 \label{eq:criticalreduction}
\end{equation}
The relaxed radial potential has a finite downward curvature jump, whereas the kinetic coefficient along the instantaneous minimum diverges when we parametrize the trough by $\phi$. The full two-field metric nevertheless remains regular. These identities expose a nonuniform limit of the angular-minimum reduction, not a singularity of the underlying field space. The finite-rate trajectory must therefore obey the full equations, \eqnref{eq:bg}. Heavy-field effective theories require a mass hierarchy and controlled time variation \cite{HeavyEFT}. The heavy-dilaton reduction in Ref.~\cite{PirzadaAxion2026} operates in an adiabatic regime; here the angular restoring force vanishes, so we retain angular inertia rather than integrate it out. A finite CP bias smooths this critical limit according to \eqnref{eq:static}.

\subsection{Parameter choices and dynamical lag}
For the illustrated effective action parameters we take
\begin{equation}
 \xi=4600,\qquad \frac\mu\mpl=\frac2{487},\qquad \frac{f_a}{\mpl}=0.01,\qquad
 \frac A{\lambda_d}=10^{-3},\qquad \kappa_1=\kappa_2=\frac12.
\end{equation}
The amplitudes are specified by the effective action conditions
\begin{equation}
 \phi_c=\mpl\sqrt{\frac{80}{3\xi}},\qquad
 \chi_2(\phi_c)=8\times10^{-5}V_d(\phi_c),\qquad
 \chi_1(\phi_c)=\frac{4\chi_2(\phi_c)}{s_2},\quad
 B_i(\phi_c/\mu)^{p_{A,i}}=10\chi_i(\phi_c).\label{eq:inputs}
\end{equation}
We set the matching amplitudes in \eqnref{eq:inputs} for the action \eqnref{eq:matchedaction}. The gauge group and matter content fix the exponents. The retained invariant and quark contributions together leave $0.9906V_d$ at the symmetric crossing. We normalize $\Pz(k_*)=2.1\times10^{-9}$ at $k_*=0.05\,\mathrm{Mpc}^{-1}$ and $\nn_*=55$ and scale $A$ and $B_i$ and the susceptibilities with $\lambda_d$. The pivot assignment parametrizes the post inflationary expansion history. The resulting parameters define one effective action over the inflationary interval.

A subdominant angular potential can control transverse stability. On a nearly radial trajectory at vanishing phase
\begin{equation}
 \frac{m_\theta^2}{H^2}
 =4(3-\epsilon)\frac{\mpl^2}{f_\theta^2}\frac{\chi_2}{V_J}(r_\chi-s_2^{-1}),\qquad
 f_\theta^2=G_{\theta\theta},\qquad m_\theta^2=\frac{U_{,\theta\theta}}{f_\theta^2}.
\end{equation}
The factor $\mpl^2/f_\theta^2$ can therefore make the transverse mass large even when the angular potential contributes little to the total energy. This is the key separation in the model. The radial plateau controls the CMB window, while the compact angular direction remains capable of a strong late-time response. It explains why the phase choices leave the large-scale observables nearly unchanged but produce markedly different small-scale amplification.

The initial solution lies near the stable angular minimum on the radial plateau. For the central phase $\delta=1.3\times10^{-8}$ the bare crossing is at $\nn_c\simeq16.87$ and the entropy mass becomes negative about $0.0042$ e fold earlier. We determine the crossing time from the full background evolution. The gauge radial force contributes to the expansion after the crossing and therefore the leading plateau estimate $\nn\simeq3\xi\phi^2/(4\mpl^2)$ is insufficient for assigning the amplified scale.

At the bare crossing, the background displacement is only $\theta\simeq3.11\times10^{-7}$, far below the instantaneous minimum at $\theta_{\rm tr}\simeq1.83\times10^{-3}$. The field therefore remains close to the unstable branch while its angular perturbations grow. The subsequent evolution reaches $\min(m_s^2/H^2)\simeq-59.29$ and $\max(\Omega/H)\simeq0.472$. At the mass minimum, the Hessian, bending and geometric contributions are approximately $(-59.29,0.00466,-0.00101)H^2$. Their hierarchy identifies the potential Hessian as the driver of amplification. Negative field-space curvature is present, but it does not dominate this trajectory, unlike the curvature-driven regime of geometrical destabilization \cite{RenauxPetel2016,Sidetracked}.

\begin{figure}[!htbp]
\centering\includegraphics[width=\textwidth]{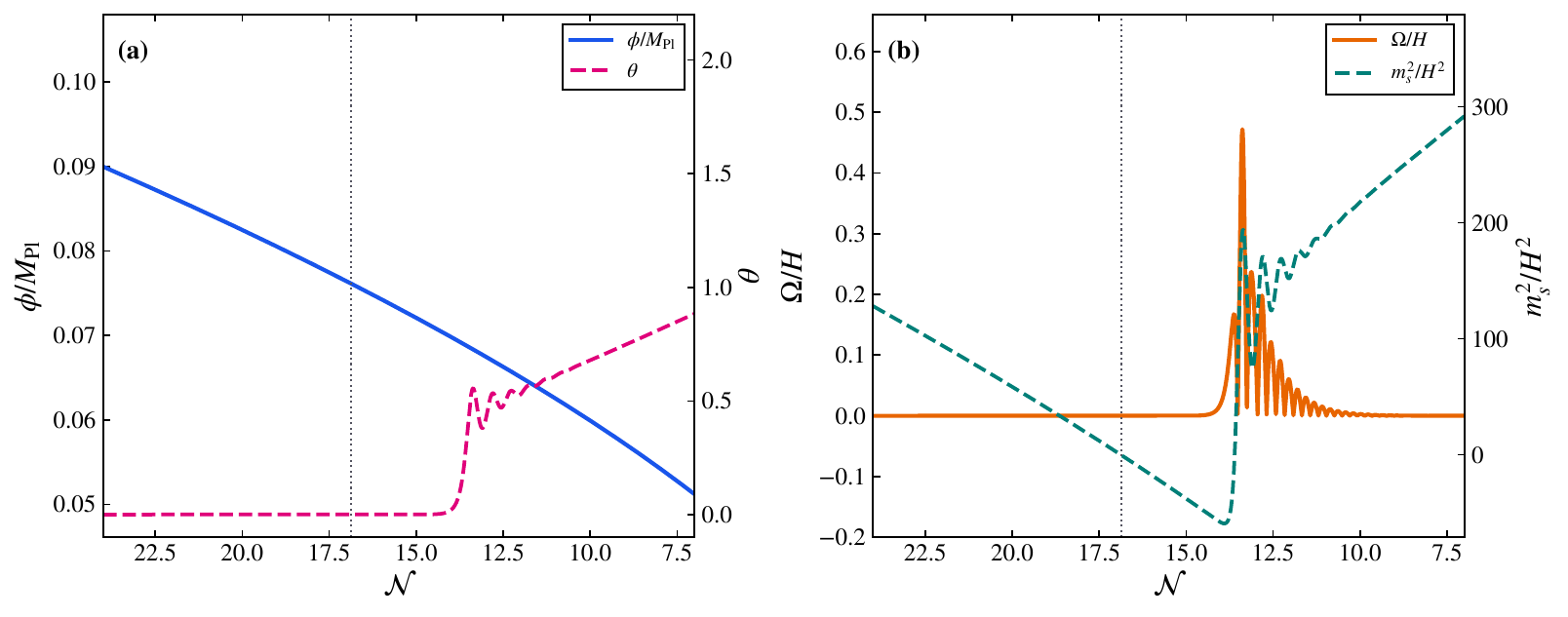}
\caption{Background evolution for the central phase. (a) Radial field (solid, left axis) and angular field (dashed, right axis). (b) Turn rate (solid, left axis) and entropy mass (dashed, right axis). Each panel uses a common remaining e fold axis, with time increasing toward the right. The dotted vertical line marks $\chi_1=4\chi_2/s_2$. The delayed angular departure and subsequent bend distinguish the dynamical trajectory from the instantaneous minimum.}
\label{fig:bg}
\end{figure}

The resulting radial and angular histories together with the turn rate and entropy mass appear in \figref{fig:bg}. The figure provides the direct dynamical link between the analytically identified mass crossing and the delayed conversion interval.

\section{Entropy conversion and the linear spectrum}\label{sec:perturbations}
\subsection{Fluctuations derived from the action}
We eliminate the lapse and shift and obtain the quadratic action for covariant spatially flat-gauge fluctuations $Q^I$ \cite{GongTanaka2011,TransportGuide,PyTransport}
\begin{align}
 S^{(2)}&=\frac12\int\dd t\,\dd^3x\,a^3\left[G_{IJ}D_tQ^ID_tQ^J-a^{-2}G_{IJ}\partial_iQ^I\partial_iQ^J-M_{IJ}Q^IQ^J\right],\\
 M^I{}_J&=G^{IK}\nabla_J\nabla_KU-R^I{}_{LMJ}\dot\vphi^L\dot\vphi^M
 -\frac{1}{\mpl^2a^3}D_t\left(\frac{a^3}{H}\dot\vphi^I\dot\vphi_J\right).\label{eq:mass}
\end{align}
Here $R^I{}_{LMJ}$ is the field space Riemann tensor in the convention of Ref.~\cite{TransportGuide} yielding \eqnref{eq:entropy}. Dividing the lower index gravitational contribution by $H^2$ yields
\begin{equation}
 -\frac1{\mpl^2}\left[(3-\epsilon)v_Iv_J+(D_Nv)_Iv_J+v_I(D_Nv)_J\right],
\end{equation}
The first expression follows from differentiating $a^3Hv_Iv_J$. In two dimensions, the curvature contribution to $M_{IJ}/H^2$ is $\Rfs[(v_Kv^K)G_{IJ}-v_Iv_J]/2$. Keeping these terms explicit matters near the crossing, where the acceleration and field-space contributions need not track the potential Hessian. The resulting mass matrix governs the coupled mode equation
\begin{equation}
 D_N^2Q^I+(3-\epsilon)D_NQ^I+\left[\frac{k^2}{a^2H^2}\delta^I{}_J+\frac{M^I{}_J}{H^2}\right]Q^J=0.\label{eq:modes}
\end{equation}
For orthonormal initial directions $e^I_a$ with $G_{IJ}e^I_ae^J_b=\delta_{ab}$ the mode index $a$ labels independent vacuum polarizations. With $k$ as the comoving wavenumber and $\dd\tau=\dd t/a$ as the conformal time the short wavelength vacuum has $Q^I_a\simeq e^I_ae^{-ik\tau}/(a\sqrt{2k})$ and $D_NQ^I_a\simeq(-1-ik/aH)Q^I_a$. The curvature and entropy spectra then follow from
\begin{equation}
 \mathcal P_{\zeta,S}=\frac{k^3}{2\pi^2}\sum_a
 \left|\frac{(T_I,S_I)Q^I_a}{\sqrt{2\epsilon}\mpl}\right|^2.\label{eq:spectra}
\end{equation}
We write $\zeta$ for curvature and $\mathcal S$ for the normalized entropy perturbation. Both tensor polarizations $\lambda=+,\times$ with amplitudes $h_\lambda$ evolve on the common background. With canonical variable $v_\lambda=a\mpl h_\lambda/2$ and polarization tensors normalized to $e^\lambda_{ij}e^{\lambda'ij}=\delta_{\lambda\lambda'}$ the tensor spectrum is $\mathcal P_T=4k^3|v_\lambda/a|^2/(\pi^2\mpl^2)$ approaching $2H^2/(\pi^2\mpl^2)$ in the de Sitter limit.

Independent complex mode and covariance evolution from the short wavelength vacuum give consistent linear spectra through the final curvature plateau. \secref{sec:collapse} examines the nonlinear conversion hierarchy.

\subsection{Finite duration entropy amplification}
Projecting along and normal to the background defines the signed turn by $D_tT^I=\omega S^I$ with $\Omega=|\omega|$. On long wavelengths
\begin{equation}
 \frac{\dd\zeta}{\dd N}\simeq2\frac{\omega}{H}\mathcal S,\qquad
 \mathcal S=\frac{HQ_s}{\dot\sigma},\qquad Q_s=S_IQ^I.
 \label{eq:source}
\end{equation}
A nearly straight trajectory can therefore amplify entropy while sourcing little curvature. The accumulated entropy enters the curvature equation only during the later bend. Rapid-bending models can amplify and transfer perturbations within one interval \cite{Palma2020,Fumagalli2020}; our solutions instead separate angular growth from the subsequent conversion. This ordering is a direct consequence of the delayed angular departure, not an imposed separation of time scales.

\begin{figure}[!htbp]
\centering\includegraphics[width=\textwidth]{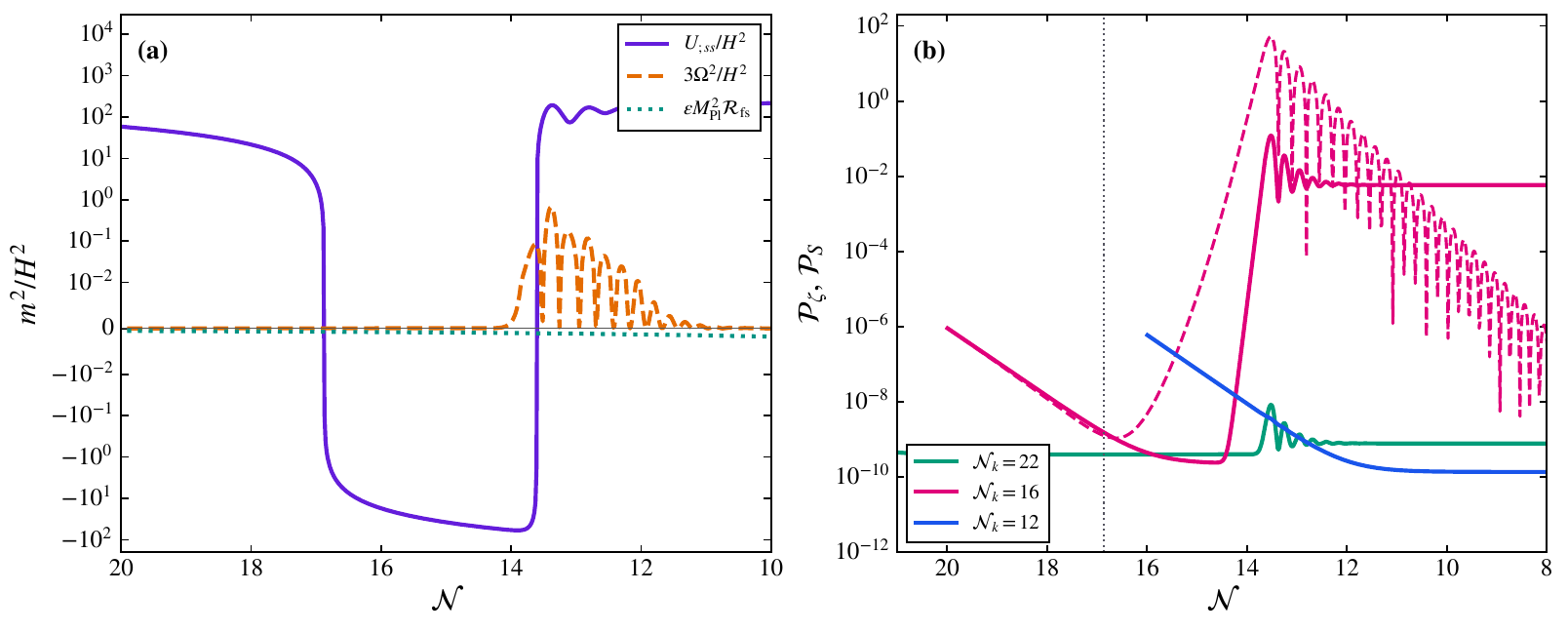}
\caption{Origin of the enhancement. (a) Potential Hessian, bending and field space curvature contributions to \eqnref{eq:entropy}. A symmetric logarithmic ordinate resolves their different magnitudes. The negative potential contribution drives the instability. (b) Curvature power for modes exiting before, near and after the transition. $\nn_k$ labels horizon exit. The dashed magenta curve is the entropy power at $\nn_k=16$, close to the peak exit time $\nn_k\simeq15.7$. The dotted vertical line marks the bare crossing. Entropy growth precedes the final curvature plateau. The early subhorizon segments describe evolving finite wavelength modes.}
\label{fig:conversion}
\end{figure}

Modes that exit well before the transition feel the positive angular mass and remain suppressed. Shorter wavelengths, by contrast, retain a stabilizing gradient term during the finite growth interval, while modes near the crossing experience both the negative Hessian and the later conversion. \figref{fig:conversion} shows the resulting localized amplification.

\subsection{Local growth equation and phase response}
Near the symmetric branch the angular equation has the leading form
\begin{equation}
 \theta''+C\theta'+\frac{m_\theta^2}{H^2}\theta=\delta J(N),\qquad
 C=3-\epsilon+\frac{\dd\ln G_{\theta\theta}}{\dd N},\quad
 m_\theta^2=\frac{U_{,\theta\theta}(\phi,0)}{G_{\theta\theta}},\label{eq:lineartheta}
\end{equation}
where primes denote forward $N$ derivatives and $J=2\mpl^4\chi_2/(s_2F^2H^2G_{\theta\theta})$ to first order in $\delta$. The linear equation gives a pre-transition solution proportional to $\delta$. Uniqueness of the initial-value problem then fixes $\theta=\delta g(N)$. The action supplies the source, and the damped angular equation determines the growth function.

We introduce $\Delta N=N-N_c$ and $m_\theta^2/H^2=-\nu\Delta N+O(\Delta N^2)$ with $\nu>0$. Treating $C=C_c$ locally and setting $\theta=e^{-C_c\Delta N/2}\psi$ reduces the homogeneous equation to the Airy equation
\begin{equation}
 \frac{\dd^2\psi}{\dd z^2}-z\psi=0,\qquad
 z=\nu^{1/3}\Delta N+\frac{C_c^2}{4\nu^{2/3}},\qquad
 \theta_h=e^{-C_c\Delta N/2}[c_A\operatorname{Ai}(z)+c_B\operatorname{Bi}(z)].\label{eq:Airy}
\end{equation}
Here $\operatorname{Ai}$ and $\operatorname{Bi}$ are Airy functions, and the incoming solution fixes $c_A$ and $c_B$. The retarded Green function incorporates the phase source. For the central trajectory, we find $\nu\simeq19.56$ and $C_c\simeq3.05$, while \eqnref{eq:gaugeslope} independently reproduces the slope. This agreement shows that the local Airy solution captures the finite response time after the bare mass crossing. For a growing amplitude $A_g$ and a fixed departure criterion $A_gg(N_d)=\theta_d$ implicit differentiation gives
\begin{equation}
 \frac{\partial N_d}{\partial\ln A_g}=-\frac1{\gamma_d},\qquad
 \gamma_d=\left.\frac{\dd\ln g}{\dd N}\right|_{N_d}.\label{eq:delayresponse}
\end{equation}
If $\gamma_d$ varies slowly, the departure time responds logarithmically as $\Delta N_d=-\gamma_d^{-1}\ln(1+\Delta A_g/A_g)$. This is the local angular delay, not yet the final curvature perturbation. The latter also depends on how the radial field responds during and after departure, which we calculate in \secref{sec:collapse}.

For a weakly varying conversion efficiency the linear fluctuation amplitude relative to the biased background scales as $\delta^{-1}$ and the linear power scales approximately as $\delta^{-2}$. The three evolved spectra give an effective peak slope near $-2.04$. This relation concerns the linearized fluctuation problem and its nonlinear validity is tested through the separate universe response below. The angular source and the bending history here follow from the common action unlike prescribed rapid bending profiles \cite{Palma2020,Fumagalli2020}. Furthermore the angular departure occurs during continued radial inflation in contrast with the prolonged waterfall in hybrid inflation \cite{MildWaterfall}.

\subsection{CMB trajectories and observational comparison}
The relation between scale and horizon exit time is
\begin{equation}
 \ln(k/k_*)=(N_k-N_*)+\ln(H_k/H_*),\qquad
 n_s-1=\frac{\dd\ln\Pz}{\dd\ln k},\quad
 \alpha_s=\frac{\dd^2\ln\Pz}{\dd(\ln k)^2},\quad
 r=\frac{\mathcal P_T}{\Pz}.\label{eq:obs}
\end{equation}
Here $N_k$ and $H_k$ denote the horizon-exit values, while $n_s$, $r$ and $\alpha_s$ are the scalar tilt, tensor-to-scalar ratio and running. At the central pivot we obtain $(n_s,r,\alpha_s)\simeq(0.9670,0.00396,-6.11\times10^{-4})$. We display the full $50\leq\nn\leq60$ trajectory to show how the prediction changes with the pivot assignment. The angular direction remains stabilized throughout this CMB window, so the radial plateau controls the large-scale observables. The same phase variation that leaves these trajectories nearly coincident produces markedly different small-scale peaks.

\begin{figure}[!htbp]
\centering\includegraphics[width=\textwidth]{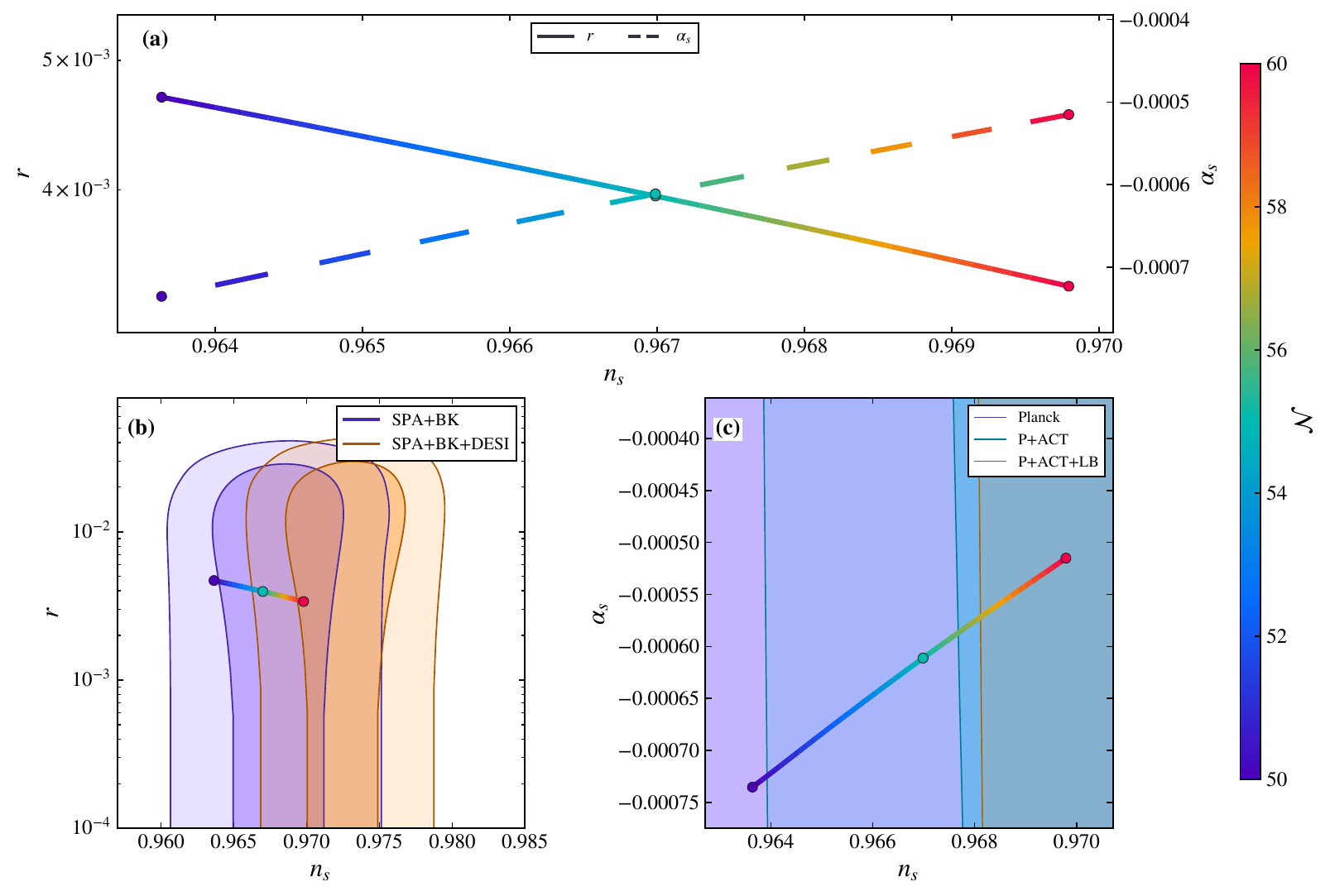}
\caption{CMB window observables, with trajectory color denoting the remaining e folds $\nn$ and markers at $\nn=50,55,60$. (a) $r$ (solid, left axis) and $\alpha_s$ (dashed, right axis) against $n_s$. (b) Logarithmic $r$ axis with SPA+BK and SPA+BK+DESI 68\% and 95\% confidence regions \cite{Balkenhol2025}. (c) Running plane zoomed to the trajectory, with the visible portions of the Planck, P+ACT and P+ACT+LB confidence regions. The phase trajectories overlap at the displayed scale. Each confidence plane retains its own likelihood assumptions.}
\label{fig:cmb}
\end{figure}

\figref{fig:cmb} presents the trajectories in the corresponding confidence planes. The SPA+BK and SPA+BK+DESI regions refer to a $\Lambda$CDM+$r$ likelihood \cite{Balkenhol2025}. The running plane shows the Planck and P+ACT and P+ACT+LB confidence regions. Each projection depends on its cosmological parameter space. A joint model likelihood involves the full predicted spectrum and the associated covariance.

\begin{figure}[!htbp]
\centering\includegraphics[width=\textwidth]{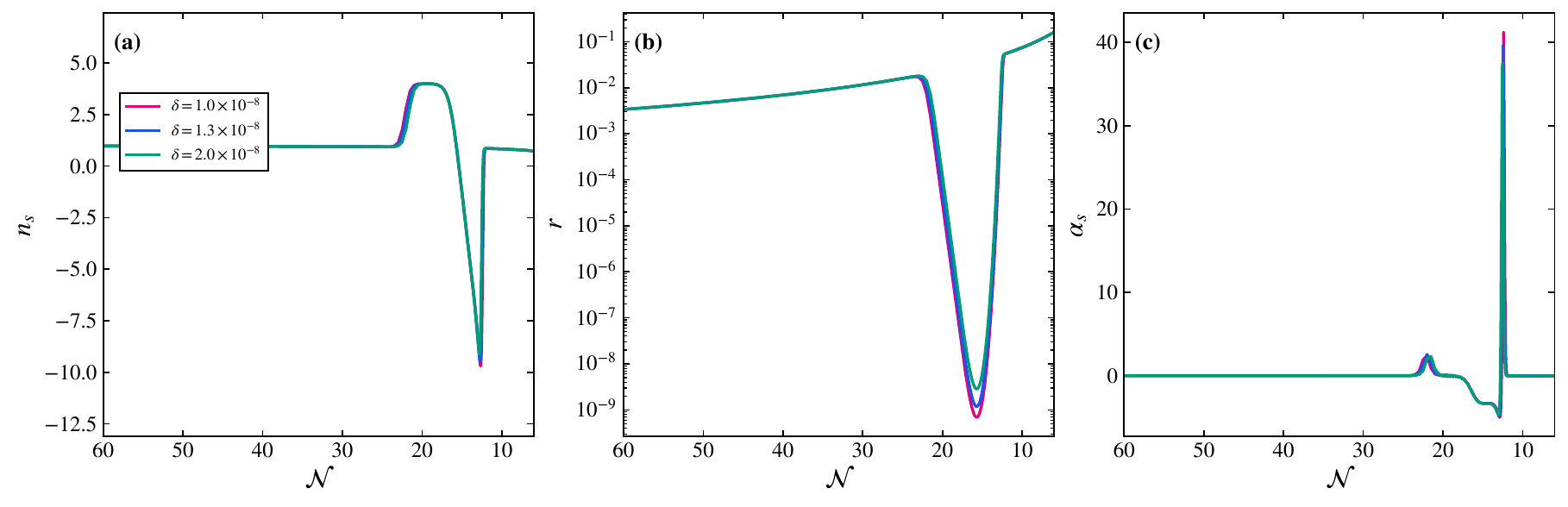}
\caption{Full scale dependent trajectories of (a) $n_s$, (b) $r$, and (c) $\alpha_s$ for the three phase choices. The horizontal coordinate is the remaining expansion at horizon exit. The excursions near the transition represent local logarithmic derivatives of the enhanced linear spectrum.}
\label{fig:full}
\end{figure}

\figref{fig:full} extends the logarithmic derivatives through the feature. Entropy conversion raises the scalar power and reduces $r$, relating all three observable trajectories.

\subsection{Pre transition fluctuations and the domain of the linear result}
The angular covariance retains the mass history accumulated before the crossing. We therefore compute the spatially flat-gauge variance directly from the evolved modes, rather than replacing the pre-transition state with a light-field estimate at the crossing.
\begin{equation}
 \Sigma^{\theta\theta}_{\rm cg}=\int_{k_{\rm IR}}^{\kappa_{\rm cg} a_cH_c}\dd\ln k\,
 \frac{k^3}{2\pi^2}\sum_a|Q_a^\theta(N_c,k)|^2.\label{eq:bandvariance}
\end{equation}
Here $k_{\rm IR}$ exits at $\nn=45$ and $N_c$ denotes the bare crossing and $\kappa_{\rm cg}<1$ is the coarse graining cut. The nearly radial trajectory makes the angular fluctuation predominantly transverse.

The variance remembers how each mode evolved while its angular mass changed and as it entered the coarse-grained sector. For the central phase the rms values are approximately $8.33\times10^{-6}$ at $\kappa_{\rm cg}=0.1$ and $2.63\times10^{-7}$ at $\kappa_{\rm cg}=0.01$ compared with the mean displacement $3.11\times10^{-7}$. The angular ensemble spans both sides of the biased trajectory even before the strongest amplification. This broad distribution reflects the underlying gauge vacuum structure where the field explores multiple branches before classical evolution dominates. Their field and momentum covariances retain the correlations emphasized in Ref.~\cite{Mishra2023}. Thus, a small mean displacement does not imply a narrow distribution relative to the angular bias.

\subsection{Scalar families and small scale probes}
\begin{figure}[!htbp]
\centering\includegraphics[width=\textwidth]{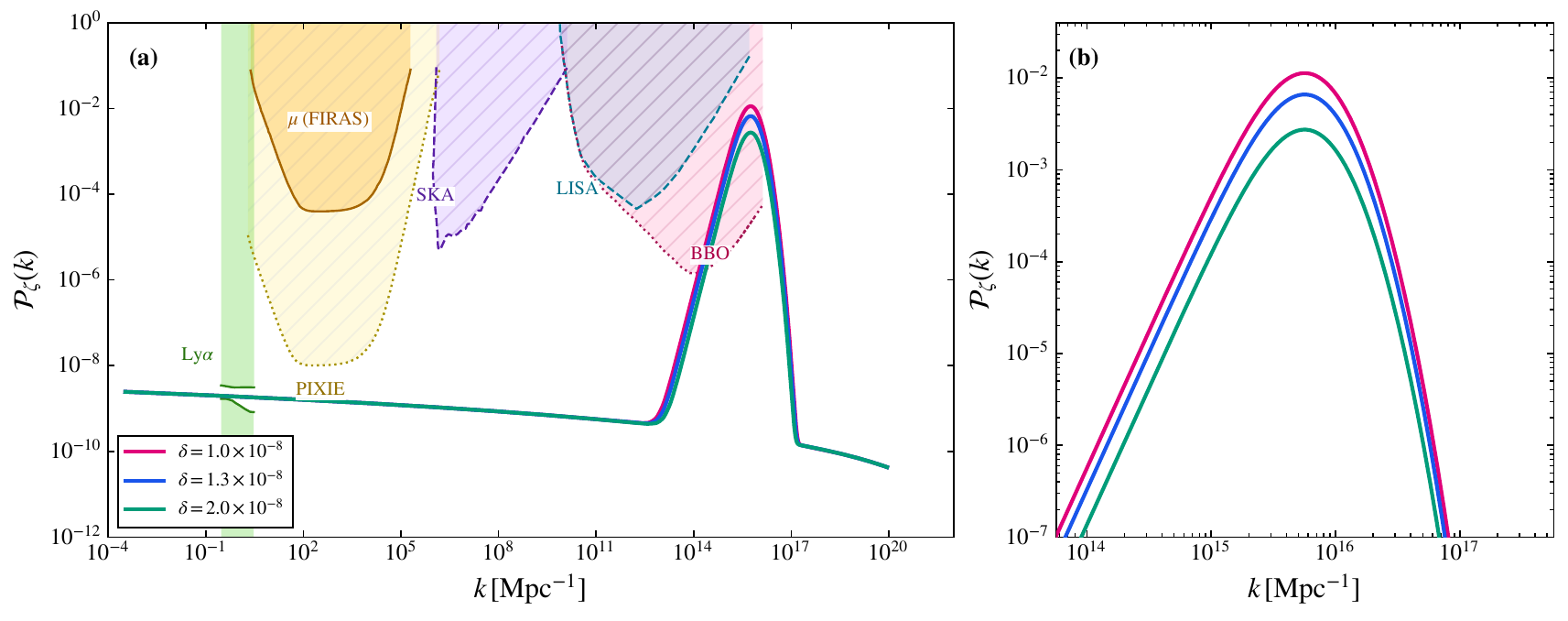}
\caption{Linear scalar power families. (a) Full evolved scale range with representative Ly$\alpha$ and FIRAS comparison bounds and together with PIXIE and SKA and LISA and BBO projections \cite{Chluba2012,InomataNakama2019}. Bright shading and darker boundaries distinguish the regions. Hatching denotes forecasts. Their applicability depends on the source spectral and observational assumptions. (b) The resolved peak and its two flanks. Curves follow the coupled linear perturbation equations over their evolved domain. The nonlinear conversion test is given in \secref{sec:collapse}.}
\label{fig:power}
\end{figure}

\tabref{tab:families} summarizes the phase families. We find their linear scalar peaks near $k=5.67\times10^{15}\,\mathrm{Mpc}^{-1}$. The peak position changes little, while its height varies substantially. This contrast reflects two different roles of the microscopic parameters. The susceptibility ratio sets the crossing scale, whereas the CP bias controls how long the trajectory remains near the unstable branch and hence the amplification. \figref{fig:power} shows the complete linear spectra, including both flanks.

Spectral distortions probe weighted integrals of scalar power through dissipation windows \cite{Chluba2012,PIXLIE}. Detector based scalar projections depend additionally on the assumed spectral shape and cosmological history \cite{SteepestGrowth,InomataNakama2019,LISA}. We display Ly$\alpha$ and FIRAS detector comparisons with solid shading for bounds and hatching for forecasts. Quantitative comparison involves the full spectrum convolved with the relevant observational response.

\section{Nonlinear conversion and spatial structure}\label{sec:collapse}
\subsection{Uniform density expansion and the conversion hierarchy}
We compute the remaining expansion $\mathscr N(X)$ from an initial spatially flat slice, using the phase-space coordinates $X^A=(\rho,\theta,\rho',\theta')$ with $\rho=\sqrt\xi\phi/\mpl$, and evolve each realization to a common final energy density. The separate universe relation on the final slice is $\zeta=\mathscr N(X)-\langle\mathscr N\rangle$ \cite{SasakiStewart,DeltaN,VernizziWands}. Here $A$ and $B$ label the four phase space coordinates and primes denote $\dd/\dd N$. With $\Sigma^{AB}=\langle\Delta X^A\Delta X^B\rangle$ and $\mathscr N_A=\partial_A\mathscr N$ and $\mathscr N_{AB}=\partial_A\partial_B\mathscr N$ the expansion gives
\begin{align}
 \zeta&=\mathscr N_A\Delta X^A+\frac12\mathscr N_{AB}(\Delta X^A\Delta X^B-\Sigma^{AB})+\cdots,\\
 V_1&=\mathscr N_A\Sigma^{AB}\mathscr N_B,\qquad
 V_2=\frac12\mathscr N_{AB}\mathscr N_{CD}\Sigma^{AC}\Sigma^{BD},\qquad
 \mathcal Q=\frac{V_2}{V_1}.\label{eq:nonlinearhierarchy}
\end{align}
The quantities $V_1$ and $V_2$ are the linear and quadratic contributions to the variance, with Wick contraction giving $V_2$. Their ratio therefore tests whether the local expansion remains hierarchically ordered for a Gaussian seed in the stated phase-space chart. In a covariant description the field space exponential map and the associated initial cumulants accompany the derivatives \cite{CovariantBispectrum}. We use $\mathcal Q$ as a response diagnostic with its covariance and slice specified as distinct from a loop corrected power spectrum.

For initial slice $i$ a fractional displacement $u$ defined by $(\theta_i,\theta_i')\mapsto(1+u)(\theta_i,\theta_i')$ at fixed radial state gives $\mathscr N_{uu}/\mathscr N_u^2\simeq1.44\times10^4$ for the central phase at $\nn_i=14.5$. Reducing the seed prolongs residence near the unstable branch. Radial evolution partly compensates the departure time shift and leaves a smaller final expansion response than the local angular delay in \eqnref{eq:delayresponse}.

Contracting the complete phase space gradient and Hessian of $\mathscr N$ with the evolved mode covariance gives the hierarchy test in \eqnref{eq:nonlinearhierarchy}. At $\nn_i=14$, the peak-mode linear separate-universe power agrees with the finite-wavelength result to $0.43\%$, even though $\mathcal Q\simeq6.83\times10^5$. Integrating over $15.3\leq\nn_k\leq18.7$ gives $V_1\simeq0.00780$ and $\mathcal Q\simeq8.03\times10^5$. These large ratios show that the quadratic correction overwhelms the linear term. Moreover, the formal angular rms exceeds the periodic field range, so the expansion about the mean trajectory has already lost perturbative control.

The same physical quantity controls both amplification and nonlinear conversion. A smaller seed delays departure from the unstable branch and accumulates more growth, so the expansion map bends most strongly where its linear tangent predicts the largest response. Nonattractor models connect residence time to curvature tails through radial slowing \cite{AtalGermani,NonperturbativeStep}, while displaced multifield solutions involve a transverse response \cite{Sidetracked}. Here the transverse response follows from angular motion across the nonperturbative vacuum branches. We must also distinguish the earlier covariance, which retains the history of heavier modes before the crossing, from the strongly amplified modes that enter the long-wavelength sector later.

To isolate one controlled nonlinear test, we choose $\nn_i=15.5$ and the already-superhorizon band $17\leq\nn_k\leq20.4$, whose angular rms is $0.00273$. The covariance trace outside the dominant direction is only $2.15\times10^{-7}$ in this chart. We evolve both outgoing branches to the density reached by the reference trajectory at $\nn=5$ and average over the Gaussian source. The resulting variance is $5.06\times10^{-9}$, compared with the linear value $3.52\times10^{-4}$, and the negative angular branch carries probability $0.4985$. The nonlinear map suppresses the variance because its tangent at the small biased seed overestimates the response across the full distribution. These numbers describe a conditional calculation with a Gaussian measure, a restricted band and one source projection, not a complete primordial-black-hole abundance.

\subsection{Spatial noise in phase space}
We formulate the stochastic problem directly in the coarse-grained phase space. In local It\^o coordinates we write $\dd X^A=\mathcal F^A\dd N+e^A_a\dd W^a$ with $D^{AB}=e^A_ae^B_a$. Here $\mathcal F^A$ is the drift and $e^A_a$ the noise amplitude and $\dd W^a$ independent Wiener increments with $\langle\dd W^a\dd W^b\rangle=\delta^{ab}\dd N$. We follow the covariant stochastic conventions of Ref.~\cite{CovariantStochastic}. For a sharp coarse graining scale $k_{\rm cg}=\kappa_{\rm cg} aH$ the leading quantum noise covariance follows from the crossing modes.
\begin{equation}
 D^{AB}(N;r)=(1-\epsilon)\frac{k_{\rm cg}^3}{2\pi^2}
 \operatorname{Re}\sum_a X^A_{k_{\rm cg},a}X^{B*}_{k_{\rm cg},a}\,
 \frac{\sin(k_{\rm cg}r)}{k_{\rm cg}r}.\label{eq:spatialnoise}
\end{equation}
Here $r$ is comoving separation and $X^A_{k,a}$ the linear mode in the phase space chart. The Fourier shell integral gives the sinc factor with its coincident value understood by continuity. The field and momentum noises retain both their cross correlations and their mass dependence \cite{Mishra2023}. This is not a small correction to a field-only prescription. The angular instability correlates the momentum with the growing transverse direction, even while the heavy modes remain oscillatory. We account for the evolving environment by evaluating the short modes along stochastic histories \cite{QuantumTail}. Spatial stochastic calculations likewise retain shell correlations \cite{Stolas}. Canonical hybrid simulations resolve structure associated with outgoing branches \cite{StolasHybrid,ForestCompaction2026}, whereas constant-roll treatments exploit an attractor relation between the field and final expansion \cite{StochasticCompaction2026}. Our calculation keeps the full phase-space source and its evolving correlations.

\subsection{Angular noise and the growing mode}
We use the transformed field chart $\vphi^I=(\rho,\theta)$ and its induced metric and connection, with $X^A=(\rho,\theta,\rho',\theta')$. If $Q^I$ and $P^I=D_NQ^I$ are the covariant perturbations, the coordinate velocity perturbation is $V^I=P^I-\Gamma^I{}_{JK}\varphi^{J\prime}Q^K$. The connection term follows by varying the coordinate velocity. It accompanies the conversion from the orthonormal fluctuation basis to the stochastic chart.

For the angular pair we define the light field comparison and a normalized commutator,
\begin{equation}
 D_0^{\theta\theta}=\frac{(1-\epsilon)H^2}{4\pi^2G_{\theta\theta}},\qquad
 \mathfrak c_{\theta v}=\frac{|\operatorname{Im}\sum_aQ^\theta_a V^{\theta *}_a|}
 {\sqrt{\sum_a|Q^\theta_a|^2\sum_a|V^\theta_a|^2}}.
 \label{eq:noiseclassicality}
\end{equation}
The second ratio compares the antisymmetric quantum correlation with the rms amplitudes of the pair. Small values characterize squeezing in the relevant variables. A classical nonlinear evolution additionally involves environmental decoherence and control of the short mode expansion. At $\nn\simeq21$ and $\kappa_{\rm cg}=0.1$, we find $D^{\theta\theta}/D_0^{\theta\theta}=1.16\times10^{-4}$ and $\mathfrak c_{\theta v}=0.986$. The heavy angular vacuum remains oscillatory beyond Hubble exit. At $\nn\simeq15.49$, the corresponding values are $9.51$ and $2.80\times10^{-5}$, while the correlation deficit is $1-\varrho_{\theta v}=3.92\times10^{-10}$, with $\varrho_{\theta v}=D^{\theta v}/\sqrt{D^{\theta\theta}D^{vv}}$. The instability changes both the amplitude and the orientation of the fluctuations in phase space.

\begin{figure}[!htbp]
\centering\includegraphics[width=\textwidth]{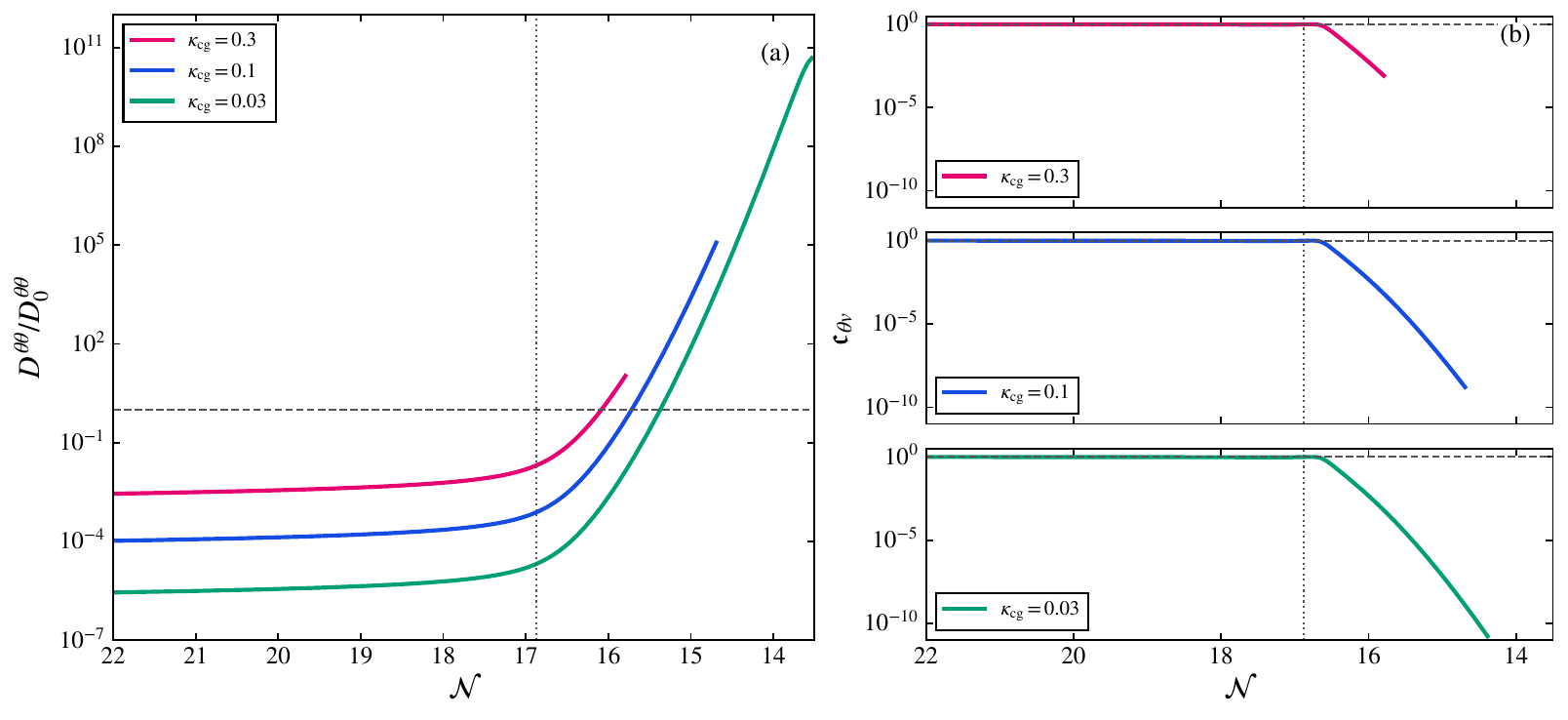}
\caption{Angular shell covariance on the central reference trajectory for modes exiting in $17\leq\nn_k\leq27$. (a) Angular noise relative to the light field expression in \eqnref{eq:noiseclassicality}. (b) Normalized angular field and velocity commutator in three aligned panels with identical axes, resolving each coarse graining choice without displacement of the data. The colors label $k_{\rm cg}=\kappa_{\rm cg} aH$, and the vertical dotted line marks the angular stability crossing. Changing $\kappa_{\rm cg}$ changes the transfer time of the common source band. Cutoff independence concerns observables after the coupled long  and short wavelength evolution. The curves quantify the linear shell source and its squeezing.}
\label{fig:shellnoise}
\end{figure}

To see why the cross correlation matters, write $q=\delta\theta$ and $v=\delta\theta'$ for the angular fluctuation pair. The CP-symmetric linear sector obeys $q'=v$, $v'=-C_\theta v-b_\theta q$, where
\begin{equation}
 C_\theta=3-\epsilon+2\Gamma^\theta{}_{\rho\theta}\rho',\qquad
 b_\theta=\frac{U_{,\theta\theta}}{G_{\theta\theta}H^2},\qquad
 \lambda_\pm=\frac{-C_\theta\pm\sqrt{C_\theta^2-4b_\theta}}2.
\end{equation}
The local drift eigenvalues are $\lambda_\pm$. In the unstable interval, the instantaneous growing coordinate is $A_+=(v-\lambda_-q)/(\lambda_+-\lambda_-)$. Linear transformation of the noise gives the exact projection identity
\begin{equation}
 D_{++}=\frac{D^{vv}-2\lambda_-D^{\theta v}+\lambda_-^2D^{\theta\theta}}
 {(\lambda_+-\lambda_-)^2}.
 \label{eq:growingnoise}
\end{equation}
However, the time dependence of the basis also enters the drift. \eqnref{eq:growingnoise} itself involves only an instantaneous covariance transformation. For a purely growing pair, $D^{\theta v}=\lambda_+D^{\theta\theta}$ and $D^{vv}=\lambda_+^2D^{\theta\theta}$, so $D_{++}=D^{\theta\theta}$. Near $\nn=15.49$ on the central trajectory, the velocity and cross terms raise the projected variance by a factor $2.36$ relative to a field-only source with the same angular variance. Replacing that variance by $D_0^{\theta\theta}$ raises the factor to $22.5$. These comparisons show why the full phase-space source matters. The error is not merely a change in normalization, because the growing direction itself mixes field and velocity. \figref{fig:shellnoise} displays the angular shell covariance together with the normalized commutator of the angular field and its velocity for the three coarse-graining choices. The transfer time shifts with $\kappa_{\rm cg}$, as expected when we change the division between long and short wavelength modes. The physical cutoff-independence test therefore applies to observables only after their coupled evolution.

At $\nn\simeq13.98$ and $\kappa_{\rm cg}=0.03$, the formal shell amplitude is $\sqrt{D^{\theta\theta}}\simeq4.84$ per square root of an e fold, already comparable with the compact angular range. This amplitude marks the point where a perturbative noise expansion about the central trajectory ceases to be reliable. We must then evolve stochastic histories together with their short modes. Constant-roll stochastic-compaction calculations exploit a single-field attractor and a controlled relation between the field and final expansion \cite{StochasticCompaction2026}. The angular bifurcation instead populates distinct outgoing branches, so a field-only source no longer captures the evolving phase-space correlations.

\subsection{Spatial gradients and angular interfaces}
The conversion map also reveals why a one-point curvature distribution cannot by itself determine spatial collapse data. Let $Y(\boldsymbol x)$ be the unit variance isotropic Gaussian source obtained by projecting the earlier band onto its dominant covariance direction. Its dimensionless spectrum is $\mathcal P_Y(k)$, normalized by $\langle Y^2\rangle=\int\dd\ln k\,\mathcal P_Y(k)=1$, and its gradient variance is $\sigma_1^2=\int\dd\ln k\,k^2\mathcal P_Y(k)$. Gaussianity makes $Y$ independent of $\boldsymbol\nabla Y$. For a differentiable local map $\zeta=\mathscr G(Y)$, the chain rule therefore gives
\begin{equation}
 \left\langle|\boldsymbol\nabla\zeta|^2\right\rangle
 =\sigma_1^2\int\frac{\dd y}{\sqrt{2\pi}}e^{-y^2/2}[\mathscr G'(y)]^2.
 \label{eq:spatialregularity}
\end{equation}
The departure relation in \eqnref{eq:delayresponse} gives the local logarithmic response $\mathscr G\simeq-C_{\log}\ln|Y-y_c|$, where $C_{\log}$ measures the local expansion response and $y_c$ marks the branch boundary. With Gaussian density $p_Y(y)=e^{-y^2/2}/\sqrt{2\pi}$, the curvature variance remains integrable. The gradient integral behaves differently. Excluding $|Y-y_c|<\varepsilon_Y$, it grows as $2C_{\log}^2p_Y(y_c)/\varepsilon_Y$. Thus the one-point curvature can remain well defined while its local spatial gradients become increasingly sensitive to how the branch boundary is resolved.

When we apply the conversion map to correlated spatial realizations, the mean curvature variance is $5.05\times10^{-9}$. Refining the spatial grid at fixed source Fourier modes changes this variance by only $0.10\%$, yet increases $\langle|\boldsymbol\nabla\zeta|^2\rangle$ by a factor $2.12$. The additional gradient power concentrates near the outgoing branch boundary. The calculation therefore separates two properties that a one-point statistic would conflate. Homogeneous conversion controls the variance, while spatial regularity controls the gradients.

For spherical radiation perturbations, let $r$ be comoving radius, $R=ae^\zeta r$ areal radius and $\delta M$ the enclosed mass excess. The compaction convention $\mathcal C=2G_N\delta M/R$ gives \cite{CompactionGR,Young2019}
\begin{equation}
 \mathcal C(r)=\frac23\left[1-(1+r\zeta')^2\right].
 \label{eq:compaction}
\end{equation}
Here $\zeta'=\partial_r\zeta$. The compaction profile therefore depends on both the maximum amplitude and the radial shape of the perturbation \cite{HaradaYooKohri2013,Musco2019,UniversalCollapse,NumericalCollapse,EscrivaCollapse2025}. Peaks calculations retain correlations between amplitudes and derivatives \cite{PbhPeaks,PeakArbitrary,PeakNonGaussian,GermaniMusco2019}, while nonlinear conversion changes their joint distribution \cite{NonGaussianCompaction}. Equation~\eqnref{eq:spatialregularity} and our refinement test identify precisely the spatial information that a one-point probability density discards.

Independently of the one-point variance, the Gaussian branch geometry admits a further analytic diagnostic. The level set $Y=y_c$ has mean comoving area
\begin{equation}
 \frac{\mathcal A}{\mathcal V}
 =\left\langle\delta_D(Y-y_c)|\boldsymbol\nabla Y|\right\rangle
 =\frac{2\sigma_1}{\pi\sqrt3}e^{-y_c^2/2}.
 \label{eq:brancharea}
\end{equation}
Here $\mathcal A,\mathcal V$ are comoving area and volume, and $\delta_D$ the Dirac delta. The Gaussian density and Maxwell mean gradient give the final equality. We obtain $y_c=-0.00379$ and $\mathcal A/(\mathcal V k_{\rm peak})=0.0767$. At fixed $\phi$ on the broken branch, the planar first integral gives the quasistatic interface tension. Differentiating the vacuum energy at the two stationary minima gives its CP bias,
\begin{equation}
 \sigma_w=\int_{-\theta_v}^{\theta_v}\dd\theta\,
 \sqrt{2G_{\theta\theta}(U-U_v)},\qquad
 |\Delta U|=\frac{2\mpl^4\chi_2}{F^2}
 \frac{|\delta\sin2\theta_v|}{\sqrt{1-\kappa_2\cos^2\theta_v}}+O(\delta^2).
 \label{eq:walltension}
\end{equation}
At $\nn=15.5$, we find $\sigma_w\simeq8.34\times10^{-12}\mpl^3$ and $|\Delta U|/(\sigma_wH)\simeq3.58\times10^{-6}$. The CP bias pressure is therefore small compared with the curvature pressure on a Hubble-sized interface. As in axion-wall dynamics \cite{AxionWalls}, spatial gradients also generate directional stress. With $g_{rr}=B^2$, radial and tangential pressures $p_r,p_t$ obey
\begin{equation}
 p_r-p_t=B^{-2}G_{IJ}\partial_r\vphi^I\partial_r\vphi^J\geq0.
 \label{eq:anisotropicstress}
\end{equation}
The potential cancels from this pressure difference, leaving the anisotropy controlled by spatial gradients alone. Conversion into an approximately isotropic radiation fluid is therefore a physical matching condition for applying radiation-era collapse dynamics. The variance, derivative response and interface stress probe distinct parts of this matching problem.

\subsection{Vacuum matching and reheating}\label{sec:reheating}
The inflationary vacuum and particle production depend on different combinations of microscopic parameters. For positive constants $c_{ih}$,
\begin{equation}
 y_{ih}\mapsto c_{ih}y_{ih},\qquad
 \Lambda_{{\rm UV},i}^{b_{{\rm UV},i}}\mapsto
 \Lambda_{{\rm UV},i}^{b_{{\rm UV},i}}\prod_hc_{ih}^{-\Delta b_{ih}}
 \label{eq:matchingdegeneracy}
\end{equation}
preserves \eqnref{eq:fullmatching} at fixed PQ masses and light-sector matching coefficients. The inflationary potential is therefore unchanged, even though the individual fermion masses and their production rates vary.

The extrapolated inflationary potential has a formal minimum $U_{\min}=-5.42\times10^{-12}\mpl^4$ near $\rho=0.311$. The negative term with power $p_{A,2}=24/29$ dominates near the origin. Writing $V_J=V_0+\widetilde V_J$, a Minkowski vacuum at $(\phi_v,\theta_v)$ obeys
\begin{equation}
 \partial_I V_J|_v=0,\qquad V_0=-\widetilde V_J|_v,\qquad
 U_{;IJ}|_v=\frac{\mpl^4}{F_v^2}\partial_I\partial_JV_J|_v .
 \label{eq:vacuumcounterterm}
\end{equation}
We obtain $V_0=6.69\times10^{-12}\mpl^4$ and $\rho_v=0.3555$ for this formal matching. The inflationary spectra, by contrast, use $V_0=0$. We therefore distinguish the potential used over the inflationary interval from the low-field matched vacuum that must support reheating.

For such a stable vacuum, the Yukawa interaction in \eqnref{eq:microYukawa} gives the Einstein frame mass $m_f^E=y_f\phi\mpl/\sqrt F$. Let $\psi_A$ be a canonical scalar mass eigenmode with $\delta\vphi^I=e_A^I\psi_A$, $G_{IJ}e_A^Ie_B^J=\delta_{AB}$ and mass $m_A$. Expansion of the fermion mass gives
\begin{equation}
 g_{Af}=e_A^\phi\partial_\phi m_f^E
 =\left.\frac{e_A^\phi y_f\mpl^3}{F^{3/2}}\right|_v,\qquad
 \Gamma_{A\to f\bar f}=
 \frac{d_f g_{Af}^2m_A}{8\pi}
 \left(1-\frac{4(m_f^E)^2}{m_A^2}\right)^{3/2}.
 \label{eq:reheatwidth}
\end{equation}
Here $d_f$ is the fermion gauge multiplicity. The spin sum is $2d_fg_{Af}^2[m_A^2-4(m_f^E)^2]$. Two body phase space gives the width for $m_A>2m_f^E$ and perturbatively resolved final states. Mixing enters through $e_A^\phi$. Around a quadratic minimum, oscillation averaging gives $\dot\varrho_A+3H\varrho_A=-\Gamma_A\varrho_A$ and $\dot\varrho_r+4H\varrho_r=\sum_A\Gamma_A\varrho_A$, where $\Gamma_A$ is the total width and $\varrho_A,\varrho_r$ are scalar and radiation energy densities \cite{ReheatingReview}. Thermal contact with the visible sector and rates above $H$ permit a common bath.

Energy and entropy conservation provide a second constraint, independent of the detailed decay channel, on the post-inflationary expansion history \cite{DaiReheating}. Define $N_{\rm reh}=\ln(a_{\rm reh}/a_{\rm end})$, the average total equation of state $\bar w=N_{\rm reh}^{-1}\int w\,\dd N$ and $T_{\rm reh}$ at the onset of thermal radiation domination. For constant endpoint degrees of freedom and conserved later entropy,
\begin{align}
 T_{\rm inst}&=\left(\frac{30\varrho_{\rm end}}{\pi^2g_{\rho,{\rm reh}}}\right)^{1/4},
 &T_{\rm reh}&=T_{\rm inst}e^{-3(1+\bar w)N_{\rm reh}/4},\\
 \nn_*&=\nn_{\rm inst}-\frac{1-3\bar w}{4}N_{\rm reh},
 &\nn_{\rm inst}&=\ln\left[\frac{T_0H_*}{k_*T_{\rm inst}}
 \left(\frac{g_{s,0}}{g_{s,{\rm reh}}}\right)^{1/3}\right].
 \label{eq:reheatmatching}
\end{align}
Here $\varrho_{\rm end}=3\mpl^2H_{\rm end}^2$, $T_{\rm inst}$ is the instantaneous conversion temperature, $T_0$ today's photon temperature and $g_\rho,g_s$ the energy and entropy degrees of freedom. We use $a_0=1$, $T_0=2.7255\,{\rm K}$, $g_{s,0}=43/11$ and $g_{\rho,{\rm reh}}=g_{s,{\rm reh}}=106.75$. The evolved background gives $T_{\rm inst}=2.37\times10^{15}\,{\rm GeV}$ and $\nn_{\rm inst}=55.74$. For $\nn_*=55$, an average $\bar w=0$ requires $N_{\rm reh}=2.947$ and $T_{\rm reh}=2.59\times10^{14}\,{\rm GeV}$.

Accordingly, radiation reentry of the scalar peak requires $k_{\rm peak}<k_{\rm reh}=a_{\rm reh}H_{\rm reh}$. Entropy conservation and the radiation Friedmann equation give $k_{\rm reh}=1.71\times10^7(T_{\rm reh}/{\rm GeV})\,{\rm Mpc}^{-1}$ for the stated bath. Thus $T_{\rm reh}>3.31\times10^8\,{\rm GeV}$ at the illustrated peak. The pivot relation admits $\bar w<0.274$ within $0\leq\bar w<1/3$. These bounds make the reheating assumption testable rather than merely a choice of pivot convention. The horizon-mass and tensor estimates below apply only to histories that satisfy them.

\subsection{Gauge normalization and the characteristic mass}
Varying an action coefficient moves the angular transition physically. Let $z=\bar\chi_1/\bar\chi_{1,0}$, vary the corresponding invariant coefficient $B_1$ by the common factor, and hold the remaining coefficients constant. Since $p_1-p_2=54/29$, the symmetric stability condition gives
\begin{equation}
 \frac{\rho_c(z)}{\rho_c(1)}=z^{-29/54},\qquad
 \frac{k_c}{k_*}=e^{\nn_*-\nn_c}\frac{H_c}{H_*}.
 \label{eq:crossingscale}
\end{equation}
Here $\rho\equiv\sqrt{\xi}\phi/\mpl$ is the dimensionless radial coordinate used in the numerical tables, $k_c$ is the comoving wave number at the angular crossing and $z$ is the normalized action coefficient. The first relation follows from the chiral curvature ratio. The second follows from $k=aH$ at both exits. Entropy conservation in radiation domination gives $M_H\simeq14.0M_\odot[k/(10^6\,\mathrm{Mpc}^{-1})]^{-2}$ for $g_\rho=g_s=106.75$. Consequently,
\begin{equation}
 \frac{M_H(k_c(z))}{M_H(k_c(1))}
 =e^{2[\nn_c(z)-\nn_c(1)]}
 \left[\frac{H_*(z)H_c(1)}{H_c(z)H_*(1)}\right]^2.
 \label{eq:massshift}
\end{equation}
For the common pivot assignment $\nn_*=55$, full background evolution gives $(\nn_c,M_H/M_\odot)=(16.87,4.52\times10^{-18})$ at $z=1$, $(21.85,9.27\times10^{-14})$ at $z=0.8$, and $(23.52,2.63\times10^{-12})$ at $z=0.75$. The large mass shift reflects the coefficient dependence of both the expansion history and the Hubble rate. These values refer to the horizon mass at the angular crossing, not directly to the final primordial-black-hole mass. The collapse peak also depends on the amplified band, spatial profiles and critical scaling \cite{CriticalPBH,Tokeshi2020}.

\begin{figure}[!htbp]
\centering\includegraphics[width=\textwidth]{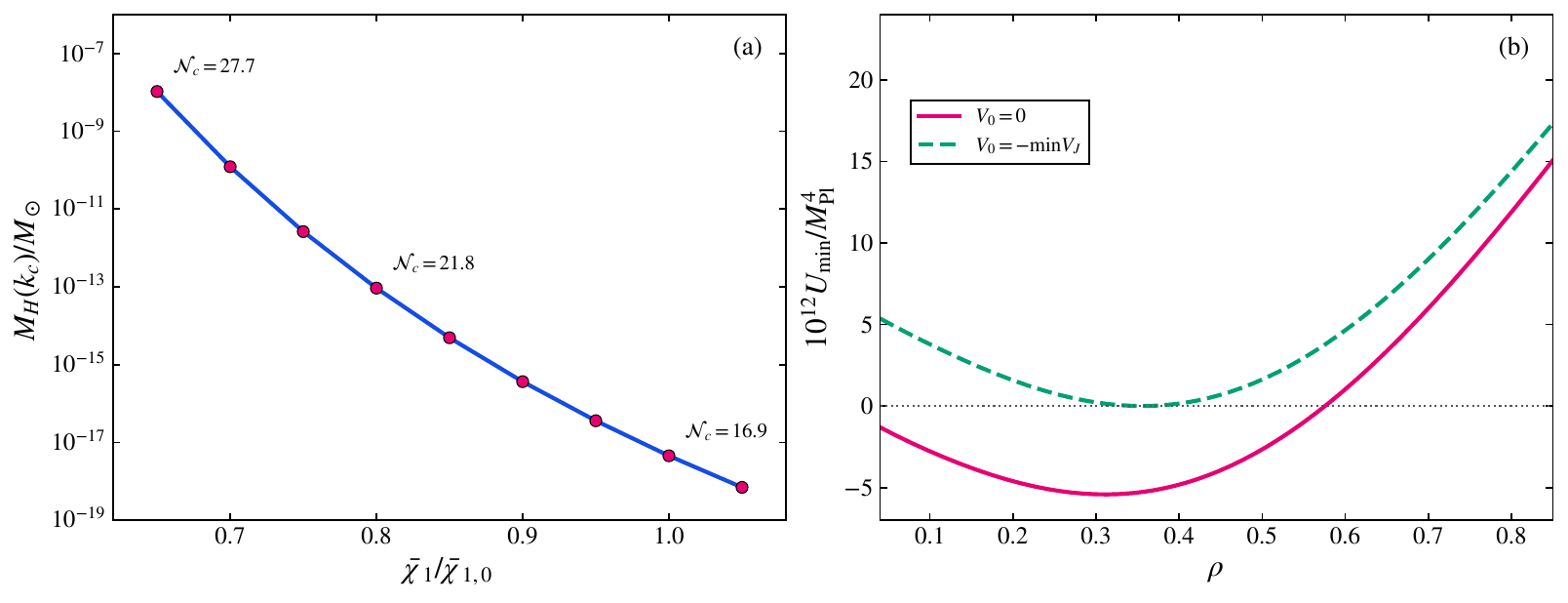}
\caption{Action dependence of the mass scale and vacuum matching. (a) Radiation era horizon mass associated with the angular crossing, for the coefficient variation in \eqnref{eq:crossingscale}. Annotations give the remaining expansion at the crossing. The pivot assignment is $\nn_*=55$. (b) Formal angular minimized low field potential with the inflationary convention $V_0=0$ and with the Minkowski renormalization condition in \eqnref{eq:vacuumcounterterm}. The low field curves illustrate the matching condition. Their use as a cosmological endpoint additionally depends on the microscopic decoupling regime.}
\label{fig:massvacuum}
\end{figure}

The coefficient dependence of the crossing mass and the low field vacuum normalization are collected in \figref{fig:massvacuum}.

\section{Scalar induced gravitational waves}\label{sec:gw}
We now evaluate the radiation-era tensor response conditional on the calculated linear scalar spectra and the disconnected part of their four-point function. Because tensor sourcing is quadratic in the scalar perturbations, the complete tensor power depends on both disconnected products and the connected scalar trispectrum \cite{Adshead2021,CaiPiSasaki2019}. We first isolate the disconnected contribution. This conditional convolution shows how the linear amplification alone feeds the radiation-era tensor source. For the stated radiation transfer function \cite{KohriTerada2018,Domenech2021,SIGWfast},
\begin{equation}
 \Omega_{\rm GW,RD}^{\rm disc}(k)=\frac16\int_0^\infty\dd v\int_{|1-v|}^{1+v}\dd u\,
 \left[\frac{4v^2-(1+v^2-u^2)^2}{4uv}\right]^2
 \mathcal I(u,v)\Pz(ku)\Pz(kv),\label{eq:SIGW}
\end{equation}
where $\boldsymbol q$ is the internal comoving wavevector, $v=|\boldsymbol q|/k$, $u=|\boldsymbol k-\boldsymbol q|/k$ and $\Theta$ is the Heaviside function,
\begin{align}
 \mathcal I(u,v)&=\frac12\left[\frac{3b}{4u^3v^3}\right]^2
 \left\{\left[-4uv+b\ln\left|\frac{3-(u+v)^2}{3-(u-v)^2}\right|\right]^2
 +\pi^2b^2\Theta(u+v-\sqrt3)\right\},\\
 b&=u^2+v^2-3.
\end{align}
The factor $1/2$ in $\mathcal I$ performs the oscillation average and fixes the normalization in \eqnref{eq:SIGW}. The logarithmic resonance at $u+v=\sqrt3$ occurs when the sum of the scalar acoustic frequencies matches the tensor frequency, with sound speed $1/\sqrt3$. The convolution therefore smooths and redistributes the scalar feature, and can shift the tensor peak away from the scalar one. For numerical integration, we change variables to $s=u+v$ and $d=|u-v|$, for which $s\geq1$ and $0\leq d\leq1$; the symmetry accounts for the Jacobian. In the constant-spectrum limit, we recover $\Omega_{\rm GW,RD}^{\rm disc}\simeq0.822\Pz^2$.

We define $\Omega_{\rm GW}=(\dd\varrho_{\rm GW}/\dd\ln k)/(3\mpl^2H^2)$ and $h=H_0/(100\,{\rm km\,s^{-1}Mpc^{-1}})$. Entropy conservation gives
\begin{equation}
 h^2\Omega_{\rm GW,0}^{\rm disc}=h^2\Omega_{r,0}\frac{g_{\rho,f}}{g_{\rho,0}}
 \left(\frac{g_{s,0}}{g_{s,f}}\right)^{4/3}\Omega_{\rm GW,RD}^{\rm disc},\qquad f=\frac{ck}{2\pi a_0}.
\end{equation}
Here $g_\rho,g_s$ count energy and entropy degrees of freedom, $\Omega_{r,0}$ is the present radiation density fraction, and the subscripts $f,0$ denote the end of tensor sourcing in radiation domination and today. The redshift prefactor is $1.60\times10^{-5}$. Entropy conservation gives $T\propto(ag_s^{1/3})^{-1}$, while the radiation density scales as $g_\rho T^4$. Their combination accounts for the two factors of relativistic degrees of freedom. The convolution obeys the exact homogeneity relation
\begin{equation}
 \Omega_{\rm GW}^{\rm disc}[c\Pz]=c^2\Omega_{\rm GW}^{\rm disc}[\Pz].
 \label{eq:tensorhomogeneity}
\end{equation}
We set $a_0=1$ and restore $c$ in the physical frequency $f$. As a result, the approximately inverse square phase dependence of the scalar power yields an approximately inverse fourth power tensor response when the spectral shape changes weakly. \tabref{tab:families} displays the computed amplitudes. Their common peak frequency reflects the nearly constant susceptibility crossing scale.

\begin{table}[!htbp]
\centering
\caption{Linear scalar families and their conditional radiation era tensor response. The tensor peaks occur near $f=9.71\,\mathrm{Hz}$.}
\label{tab:families}
\begin{tabular}{ccc}
\toprule
$10^8\delta$ & $\mathcal P_{\zeta,\max}$ & $h^2\Omega_{\rm GW,0,\max}^{\rm disc}$\\
\midrule
$1.00$ & $1.130\times10^{-2}$ & $1.092\times10^{-9}$\\
$1.30$ & $6.612\times10^{-3}$ & $3.738\times10^{-10}$\\
$2.00$ & $2.741\times10^{-3}$ & $6.422\times10^{-11}$\\
\bottomrule
\end{tabular}
\end{table}

\begin{figure}[!htbp]
\centering\includegraphics[width=\textwidth]{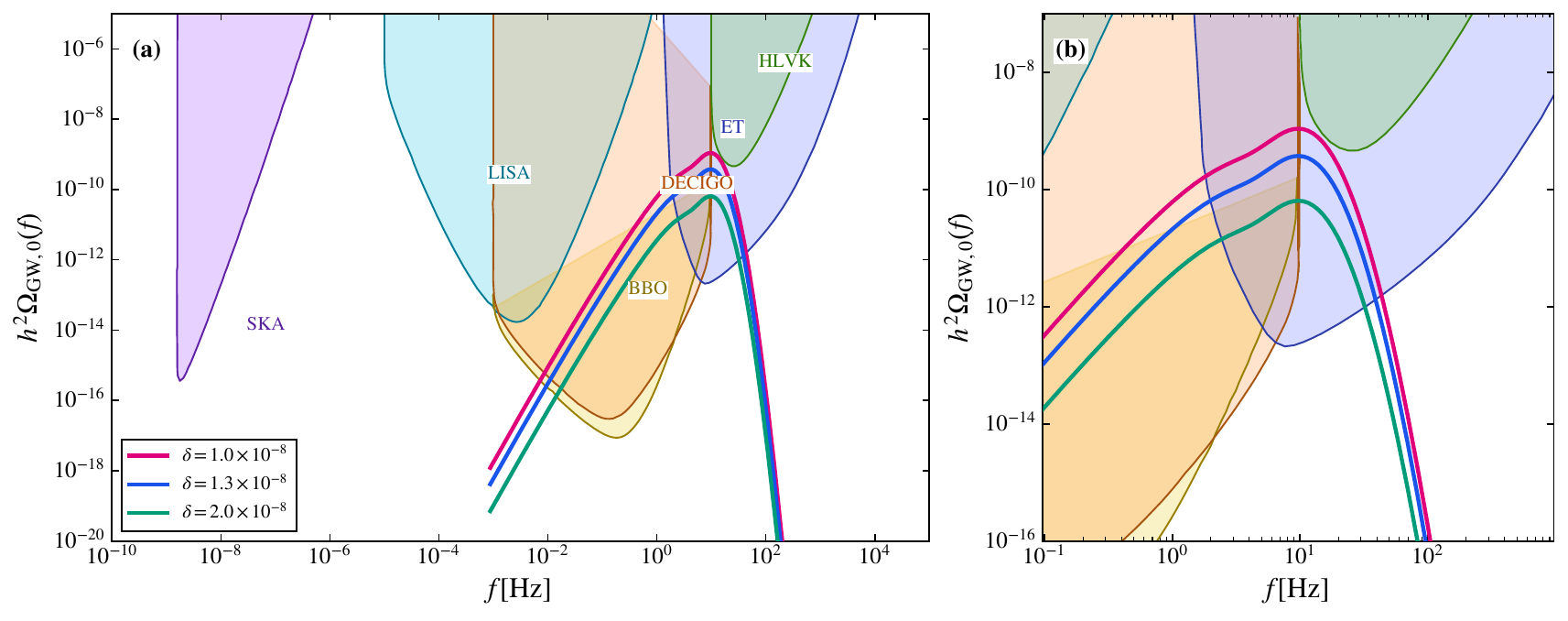}
\caption{Radiation era scalar induced gravitational waves from the chiral scalar spectra. (a) Broad frequency range with illustrative detector envelopes. (b) Resolved tensor peak. The curves give the disconnected Gaussian contribution from the linear scalar spectra. Detector envelopes indicate characteristic observing bands. Their normalization and observing assumptions enter a quantitative sensitivity calculation. }
\label{fig:gw}
\end{figure}

\figref{fig:gw} shows the conditional radiation era tensor response for the three scalar families. The broad and resolved views distinguish the full frequency dependence from the peak region, while the plotted curves isolate the disconnected Gaussian contribution from the linear scalar spectra.

The complete tensor source must also include the disconnected products of the nonlinear scalar two-point function and the connected trispectrum \cite{Adshead2021,CaiPiSasaki2019}. This distinction matters here because the conversion response in \secref{sec:collapse} is strongly nonlinear. The plotted curves therefore represent the conditional response sourced by the linear spectrum, not the complete prediction. A quantitative detector forecast must additionally fold in the detector noise, observing time and foreground model \cite{LISA}.

\FloatBarrier
\section{Discussion and conclusions}
Our results establish a direct relation between a localized inflationary enhancement and the changing balance of two confining vacuum energies. Many multifield constructions introduce the transverse mass profile as an independent input. Here, heavy-fermion decoupling and neutral-meson alignment instead determine the representation-dependent susceptibility powers, the periodic angular vacuum and its radial contribution. The trace anomaly fixes the radial logarithm, while renormalization-group matching fixes the relative evolution of the two gauge sectors before we solve the cosmological equations. The important change is conceptual as well as technical. The angular instability is no longer an externally chosen feature. It follows from the same microscopic data that determine the radial potential and the global vacuum structure. 

The dynamical consequence becomes clearest when we ask whether the angular coordinate can be eliminated. Near the symmetric crossing, the relaxed radial curvature changes by a finite amount, but the kinetic coefficient induced by following the instantaneous angular minimum diverges. This divergence does not signal a singularity in the full scalar manifold. It signals that the minimum-tracking approximation has become nonuniform. We therefore retain angular inertia and Hubble damping. The resulting trajectory allows entropy perturbations to grow before substantial bending begins. Our mass decomposition further shows that the potential Hessian, not the negative field-space curvature, drives the instability for the benchmark studied here. This distinguishes the mechanism from curvature-dominated geometrical destabilization and explains how a strong late transverse response can coexist with a nearly unchanged radial plateau and CMB window.

The delayed departure also explains why the nonlinear response cannot be read from the linear spectrum alone. The incoming angular seed controls both the tangent and the curvature of the expansion map. When we evolve the earlier Gaussian band across both outgoing branches, the nonlinear map suppresses the one-point curvature variance relative to linear conversion. Yet sharp gradients persist near the branch boundary. Our spatial identity explains this contrast, and the refinement test shows that the variance and gradient response converge differently. The field and velocity covariance identifies the stochastic direction that feeds this map. Taken together, these results separate the information carried by a linear spectrum and a one-point curvature distribution from the spatial data needed to assess collapse. The present calculation is conditional and does not yet determine a primordial-black-hole abundance. It does show why such an abundance cannot be inferred from the peak height or the one-point variance alone.

The observable scales introduce a second layer of dependence through the post-inflationary expansion. Changing the matched gauge normalization moves the angular crossing and its horizon mass, whereas the CP phase primarily changes the amplification height. We use the Yukawa interactions and the low-field vacuum matching to test whether the required reheating history is compatible with radiation-era reentry. We then calculate the disconnected scalar-induced gravitational-wave contribution for that history. This result is conditional because the strong nonlinear conversion also generates a connected scalar trispectrum, which must enter a complete tensor prediction. The framework therefore provides a route from gauge-sector data to inflationary amplification and its later statistical and thermal consequences, while keeping explicit which observables still require a full nonlinear calculation.

The next step is to evolve the spatial configurations through fully nonlinear gravitational collapse and to compute the connected scalar trispectrum and tensor backreaction. Those calculations will determine whether the branch structure found here produces an appreciable primordial-black-hole abundance and how it modifies the complete gravitational-wave spectrum. They will also test the range over which the effective gauge description remains controlled after inflation.

\section*{Acknowledgements}
HH acknowledges support from the Doctoral Student Program of the Young Elite Scientists Sponsorship Program by CAST. TL is supported in part by the National Key Research and Development Program of China Grant No. 2020YFC2201504, by the Projects No. 11875062, No. 11947302, No. 12047503, and No. 12275333 supported by the National Natural Science Foundation of China, by the Key Research Program of the Chinese Academy of Sciences, Grant No. XDPB15, by the Scientific Instrument Developing Project of the Chinese Academy of Sciences, Grant No. YJKYYQ20190049, by the International Partnership Program of Chinese Academy of Sciences for Grand Challenges, Grant No. 112311KYSB20210012, and by the Henan Province Outstanding Foreign Scientist Studio Project, No.GZS2025008. This work was supported by the High Performance Computing Platform of Henan Normal University. 

\begingroup\scriptsize
\printbibliography

@article{Gordon2001,
  author = {Gordon, Christopher and Wands, David and Bassett, Bruce A. and Maartens, Roy},
  title = {Adiabatic and entropy perturbations from inflation},
  journaltitle = {Phys. Rev. D},
  volume = {63},
  pages = {023506},
  year = {2001},
  type = {article},
  doi = {10.1103/PhysRevD.63.023506},
  eprint = {astro-ph/0009131},
  eprinttype = {arXiv},
  eprintclass = {astro-ph},
  url = {https://arxiv.org/abs/astro-ph/0009131}
}

@article{GongTanaka2011,
  author = {Gong, Jinn-Ouk and Tanaka, Takahiro},
  title = {A covariant approach to general field space metric in multi-field inflation},
  journaltitle = {JCAP},
  volume = {03},
  pages = {015},
  year = {2011},
  type = {article},
  doi = {10.1088/1475-7516/2011/03/015},
  eprint = {1101.4809},
  eprinttype = {arXiv},
  eprintclass = {astro-ph.CO},
  note = {Erratum: JCAP 02 (2012) E01, doi:10.1088/1475-7516/2012/02/E01}
}

@article{RenauxPetel2016,
  author = {Renaux-Petel, S{\'e}bastien and Turzy{\'n}ski, Krzysztof},
  title = {Geometrical Destabilization of Inflation},
  journaltitle = {Phys. Rev. Lett.},
  volume = {117},
  number = {14},
  pages = {141301},
  year = {2016},
  type = {article},
  doi = {10.1103/PhysRevLett.117.141301},
  eprint = {1510.01281},
  eprinttype = {arXiv},
  eprintclass = {astro-ph.CO}
}

@article{Braglia2020,
  author = {Braglia, Matteo and Hazra, Dhiraj Kumar and Finelli, Fabio and Smoot, George F. and Sriramkumar, L. and Starobinsky, Alexei A.},
  title = {Generating PBHs and small-scale GWs in two-field models of inflation},
  journaltitle = {JCAP},
  volume = {08},
  pages = {001},
  year = {2020},
  type = {article},
  doi = {10.1088/1475-7516/2020/08/001},
  eprint = {2005.02895},
  eprinttype = {arXiv},
  eprintclass = {astro-ph.CO}
}

@article{KalloshLinde2022,
  author = {Kallosh, Renata and Linde, Andrei},
  title = {Dilaton-Axion Inflation with PBHs and GWs},
  journaltitle = {JCAP},
  volume = {08},
  pages = {037},
  year = {2022},
  type = {article},
  doi = {10.1088/1475-7516/2022/08/037},
  eprint = {2203.10437},
  eprinttype = {arXiv},
  eprintclass = {hep-th}
}

@article{Chluba2012,
  author = {Chluba, Jens and Erickcek, Adrienne L. and Ben-Dayan, Ido},
  title = {Probing the inflaton: Small-scale power spectrum constraints from measurements of the CMB energy spectrum},
  journaltitle = {Astrophys. J.},
  volume = {758},
  pages = {76},
  year = {2012},
  type = {article},
  doi = {10.1088/0004-637X/758/2/76},
  eprint = {1203.2681},
  eprinttype = {arXiv},
  eprintclass = {astro-ph.CO}
}

@article{BallesterosTaoso2018,
  author = {Ballesteros, Guillermo and Taoso, Marco},
  title = {Primordial black hole dark matter from single field inflation},
  journaltitle = {Phys. Rev. D},
  volume = {97},
  number = {2},
  pages = {023501},
  year = {2018},
  type = {article},
  doi = {10.1103/PhysRevD.97.023501},
  eprint = {1709.05565},
  eprinttype = {arXiv},
  eprintclass = {hep-ph}
}

@article{Young2019,
  author = {Young, Sam and Musco, Ilia and Byrnes, Christian T.},
  title = {Primordial black hole formation and abundance: contribution from the non-linear relation between the density and curvature perturbation},
  journaltitle = {JCAP},
  volume = {11},
  pages = {012},
  year = {2019},
  type = {article},
  doi = {10.1088/1475-7516/2019/11/012},
  eprint = {1904.00984},
  eprinttype = {arXiv},
  eprintclass = {astro-ph.CO}
}

@article{Tokeshi2020,
  author = {Tokeshi, Koki and Inomata, Keisuke and Yokoyama, Jun'ichi},
  title = {Window function dependence of the novel mass function of primordial black holes},
  journaltitle = {JCAP},
  volume = {12},
  pages = {038},
  year = {2020},
  type = {article},
  doi = {10.1088/1475-7516/2020/12/038},
  eprint = {2005.07153},
  eprinttype = {arXiv},
  eprintclass = {astro-ph.CO}
}

@article{HaradaYooKohri2013,
  author = {Harada, Tomohiro and Yoo, Chul-Moon and Kohri, Kazunori},
  title = {Threshold of primordial black hole formation},
  journaltitle = {Phys. Rev. D},
  volume = {88},
  number = {8},
  pages = {084051},
  year = {2013},
  type = {article},
  doi = {10.1103/PhysRevD.88.084051},
  eprint = {1309.4201},
  eprinttype = {arXiv},
  eprintclass = {astro-ph.CO},
  note = {Erratum: Phys. Rev. D 89, 029903 (2014), doi:10.1103/PhysRevD.89.029903}
}

@article{Musco2019,
  author = {Musco, Ilia},
  title = {Threshold for primordial black holes: Dependence on the shape of the cosmological perturbations},
  journaltitle = {Phys. Rev. D},
  volume = {100},
  number = {12},
  pages = {123524},
  year = {2019},
  type = {article},
  doi = {10.1103/PhysRevD.100.123524},
  eprint = {1809.02127},
  eprinttype = {arXiv},
  eprintclass = {gr-qc}
}

@article{Adshead2021,
  author = {Adshead, Peter and Lozanov, Kaloian D. and Weiner, Zachary J.},
  title = {Non-Gaussianity and the induced gravitational wave background},
  journaltitle = {JCAP},
  volume = {10},
  pages = {080},
  year = {2021},
  type = {article},
  doi = {10.1088/1475-7516/2021/10/080},
  eprint = {2105.01659},
  eprinttype = {arXiv},
  eprintclass = {astro-ph.CO}
}

@article{GermaniMusco2019,
  author = {Germani, Cristiano and Musco, Ilia},
  title = {Abundance of Primordial Black Holes Depends on the Shape of the Inflationary Power Spectrum},
  journaltitle = {Phys. Rev. Lett.},
  volume = {122},
  number = {14},
  pages = {141302},
  year = {2019},
  type = {article},
  doi = {10.1103/PhysRevLett.122.141302},
  eprint = {1805.04087},
  eprinttype = {arXiv},
  eprintclass = {astro-ph.CO}
}

@article{CaiPiSasaki2019,
  author = {Cai, Rong-Gen and Pi, Shi and Sasaki, Misao},
  title = {Gravitational Waves Induced by non-Gaussian Scalar Perturbations},
  journaltitle = {Phys. Rev. Lett.},
  volume = {122},
  number = {20},
  pages = {201101},
  year = {2019},
  type = {article},
  doi = {10.1103/PhysRevLett.122.201101},
  eprint = {1810.11000},
  eprinttype = {arXiv},
  eprintclass = {astro-ph.CO}
}

@article{KohriTerada2018,
  author = {Kohri, Kazunori and Terada, Takahiro},
  title = {Semianalytic calculation of gravitational wave spectrum nonlinearly induced from primordial curvature perturbations},
  journaltitle = {Phys. Rev. D},
  volume = {97},
  number = {12},
  pages = {123532},
  year = {2018},
  type = {article},
  doi = {10.1103/PhysRevD.97.123532},
  eprint = {1804.08577},
  eprinttype = {arXiv},
  eprintclass = {gr-qc}
}

@article{InomataNakama2019,
  author = {Inomata, Keisuke and Nakama, Tomohiro},
  title = {Gravitational waves induced by scalar perturbations as probes of the small-scale primordial spectrum},
  journaltitle = {Phys. Rev. D},
  volume = {99},
  number = {4},
  pages = {043511},
  year = {2019},
  type = {article},
  doi = {10.1103/PhysRevD.99.043511},
  eprint = {1812.00674},
  eprinttype = {arXiv},
  eprintclass = {astro-ph.CO}
}

@article{Domenech2021,
  author = {Dom\`enech, Guillem},
  title = {Scalar induced gravitational waves review},
  journaltitle = {Universe},
  volume = {7},
  number = {11},
  pages = {398},
  year = {2021},
  type = {article},
  doi = {10.3390/universe7110398},
  eprint = {2109.01398},
  eprinttype = {arXiv},
  eprintclass = {gr-qc}
}

@article{MigdalShifman1982,
  author = {Migdal, A. A. and Shifman, M. A.},
  title = {Dilaton Effective Lagrangian in Gluodynamics},
  journaltitle = {Phys. Lett. B},
  volume = {114},
  pages = {445--449},
  year = {1982},
  type = {article},
  doi = {10.1016/0370-2693(82)90089-2}
}

@article{PirzadaDilaton2026,
  author = {Pirzada and Imtiaz Khan and Mussawair Khan and Tianjun Li and Ali Muhammad},
  title = {Non-Minimal Dilaton Inflation from the Effective Gluodynamics},
  journaltitle = {JCAP},
  volume = {09},
  pages = {147},
  year = {2026},
  type = {article},
  doi = {10.1088/1475-7516/2026/09/147},
  eprint = {2603.00818},
  eprinttype = {arXiv},
  eprintclass = {hep-ph},
  url = {https://arxiv.org/abs/2603.00818}
}

@article{PirzadaAxion2026,
  author = {Pirzada and Ali Muhammad and Tianjun Li and Imtiaz Khan and Mussawir Khan},
  title = {Dilaton-Flattened Axion Inflation},
  journaltitle = {JCAP},
  volume = {08},
  pages = {045},
  year = {2026},
  type = {article},
  doi = {10.1088/1475-7516/2026/08/045},
  eprint = {2604.15194},
  eprinttype = {arXiv},
  eprintclass = {hep-ph}
}

@article{TransportGuide,
  author = {Dias, Mafalda and Frazer, Jonathan and Seery, David},
  title = {Computing observables in curved multifield models of inflation: A guide (with code) to the transport method},
  journaltitle = {JCAP},
  volume = {12},
  pages = {030},
  year = {2015},
  type = {article},
  doi = {10.1088/1475-7516/2015/12/030},
  eprint = {1502.03125},
  eprinttype = {arXiv},
  eprintclass = {astro-ph.CO},
  url = {https://arxiv.org/abs/1502.03125}
}

@article{SIGWfast,
  author = {Witkowski, Lukas T.},
  title = {{SIGWfast}: a python package for the computation of scalar-induced gravitational wave spectra},
  journaltitle = {arXiv e-prints},
  year = {2022},
  type = {misc},
  doi = {10.48550/arXiv.2209.05296},
  eprint = {2209.05296},
  eprinttype = {arXiv},
  eprintclass = {astro-ph.CO},
  url = {https://arxiv.org/abs/2209.05296}
}

@article{Bonati2016,
  author = {Bonati, Claudio and D'Elia, Massimo and Scapellato, Aurora},
  title = {Theta dependence in SU(3) Yang-Mills theory from analytic continuation},
  journaltitle = {Phys. Rev. D},
  volume = {93},
  pages = {025028},
  year = {2016},
  type = {article},
  doi = {10.1103/PhysRevD.93.025028},
  eprint = {1512.01544},
  eprinttype = {arXiv},
  eprintclass = {hep-lat},
  url = {https://arxiv.org/abs/1512.01544}
}

@article{DVV1980,
  author = {Di Vecchia, Paolo and Veneziano, Gabriele},
  title = {Chiral dynamics in the large {N} limit},
  journaltitle = {Nucl. Phys. B},
  volume = {171},
  pages = {253--272},
  year = {1980},
  type = {article},
  doi = {10.1016/0550-3213(80)90370-3}
}

@article{Ce2016,
  author = {C\`e, Marco and Garc\'ia Vera, Miguel and Giusti, Leonardo and Schaefer, Stefan},
  title = {The topological susceptibility in the large-{N} limit of {SU(N)} {Yang--Mills} theory},
  journaltitle = {Phys. Lett. B},
  volume = {762},
  pages = {232--236},
  year = {2016},
  type = {article},
  doi = {10.1016/j.physletb.2016.09.029},
  eprint = {1607.05939},
  eprinttype = {arXiv},
  eprintclass = {hep-lat}
}

@article{ExtendedPBH,
  author = {Carr, Bernard and Raidal, Martti and Tenkanen, Tommi and Vaskonen, Ville and Veermae, Hardi},
  title = {Primordial black hole constraints for extended mass functions},
  journaltitle = {Phys. Rev. D},
  volume = {96},
  pages = {023514},
  year = {2017},
  type = {article},
  doi = {10.1103/PhysRevD.96.023514},
  eprint = {1705.05567},
  eprinttype = {arXiv},
  eprintclass = {astro-ph.CO},
  url = {https://arxiv.org/abs/1705.05567}
}

@article{Palma2020,
  author = {Palma, Gonzalo A. and Sypsas, Spyros and Zenteno, Cristobal},
  title = {Seeding primordial black holes in multifield inflation},
  journaltitle = {Phys. Rev. Lett.},
  volume = {125},
  pages = {121301},
  year = {2020},
  type = {article},
  doi = {10.1103/PhysRevLett.125.121301},
  eprint = {2004.06106},
  eprinttype = {arXiv},
  eprintclass = {astro-ph.CO},
  url = {https://arxiv.org/abs/2004.06106}
}

@article{Fumagalli2020,
  author = {Fumagalli, Jacopo and Renaux-Petel, S{\'e}bastien and Ronayne, John W. and Witkowski, Lukas T.},
  title = {Turning in the landscape: A new mechanism for generating primordial black holes},
  journaltitle = {Phys. Lett. B},
  volume = {841},
  pages = {137921},
  year = {2023},
  type = {article},
  doi = {10.1016/j.physletb.2023.137921},
  eprint = {2004.08369},
  eprinttype = {arXiv},
  eprintclass = {astro-ph.CO},
  url = {https://arxiv.org/abs/2004.08369}
}

@article{Mishra2023,
  author = {Mishra, Swagat S. and Copeland, Edmund J. and Green, Anne M.},
  title = {Primordial black holes and stochastic inflation beyond slow roll. Part I. Noise matrix elements},
  journaltitle = {JCAP},
  volume = {09},
  pages = {005},
  year = {2023},
  type = {article},
  doi = {10.1088/1475-7516/2023/09/005},
  eprint = {2303.17375},
  eprinttype = {arXiv},
  eprintclass = {astro-ph.CO},
  url = {https://arxiv.org/abs/2303.17375}
}

@article{Balkenhol2025,
  author = {Balkenhol, L. and Camphuis, E. and Finelli, F. and Benabed, K. and Bouchet, F. R. and Carron, J. and Galli, S. and Hivon, E. and Khalife, A. R. and Knox, L. and Reichardt, C. L. and Vitrier, A. and Wu, W. L. K.},
  title = {Inflation at the End of 2025: Constraints on $r$ and $n_s$ Using the Latest CMB and BAO Data},
  journaltitle = {The Open Journal of Astrophysics},
  volume = {9},
  eid = {164435},
  year = {2026},
  type = {misc},
  doi = {10.33232/001c.164435},
  eprint = {2512.10613},
  eprinttype = {arXiv},
  eprintclass = {astro-ph.CO},
  url = {https://arxiv.org/abs/2512.10613}
}

@article{AlphaAttractors,
  author = {Kallosh, Renata and Linde, Andrei},
  title = {{Universality Class in Conformal Inflation}},
  journaltitle = {JCAP},
  volume = {07},
  pages = {002},
  year = {2013},
  type = {article},
  doi = {10.1088/1475-7516/2013/07/002},
  eprint = {1306.5220},
  eprinttype = {arXiv},
  eprintclass = {hep-th}
}

@article{AnandaTensor,
  author = {Ananda, Kishore N. and Clarkson, Chris and Wands, David},
  title = {{The Cosmological gravitational wave background from primordial density perturbations}},
  journaltitle = {Phys. Rev. D},
  volume = {75},
  pages = {123518},
  year = {2007},
  type = {article},
  doi = {10.1103/PhysRevD.75.123518},
  eprint = {gr-qc/0612013},
  eprinttype = {arXiv},
  eprintclass = {gr-qc},
  url = {https://arxiv.org/abs/gr-qc/0612013}
}

@article{AtalGermani,
  author = {Atal, Vicente and Germani, Cristiano},
  title = {{The role of non-gaussianities in Primordial Black Hole formation}},
  journaltitle = {Phys. Dark Univ.},
  volume = {24},
  pages = {100275},
  year = {2019},
  type = {article},
  doi = {10.1016/j.dark.2019.100275},
  eprint = {1811.07857},
  eprinttype = {arXiv},
  eprintclass = {astro-ph.CO}
}

@article{BICEPKeck,
  author = {{BICEP/Keck Collaboration} and Ade, P. A. R. and others},
  title = {{Improved Constraints on Primordial Gravitational Waves using Planck, WMAP, and BICEP/Keck Observations through the 2018 Observing Season}},
  journaltitle = {Phys. Rev. Lett.},
  volume = {127},
  number = {15},
  pages = {151301},
  year = {2021},
  type = {article},
  doi = {10.1103/PhysRevLett.127.151301},
  eprint = {2110.00483},
  eprinttype = {arXiv},
  eprintclass = {astro-ph.CO}
}

@article{BaumannTensor,
  author = {Baumann, Daniel and Steinhardt, Paul J. and Takahashi, Keitaro and Ichiki, Kiyotomo},
  title = {{Gravitational Wave Spectrum Induced by Primordial Scalar Perturbations}},
  journaltitle = {Phys. Rev. D},
  volume = {76},
  pages = {084019},
  year = {2007},
  type = {article},
  doi = {10.1103/PhysRevD.76.084019},
  eprint = {hep-th/0703290},
  eprinttype = {arXiv},
  eprintclass = {hep-th},
  url = {https://arxiv.org/abs/hep-th/0703290}
}

@article{CPVacuum,
  author = {Di Vecchia, Paolo and Rossi, Giancarlo and Veneziano, Gabriele and Yankielowicz, Shimon},
  title = {Spontaneous {CP} breaking in {QCD} and the axion potential: an effective {Lagrangian} approach},
  journaltitle = {JHEP},
  volume = {12},
  pages = {104},
  year = {2017},
  type = {article},
  doi = {10.1007/JHEP12(2017)104},
  eprint = {1709.00731},
  eprinttype = {arXiv},
  eprintclass = {hep-th}
}

@article{ChiralAxion,
  author = {Grilli di Cortona, Giovanni and Hardy, Edward and Pardo Vega, Javier and Villadoro, Giovanni},
  title = {{The QCD axion, precisely}},
  journaltitle = {JHEP},
  volume = {01},
  pages = {034},
  year = {2016},
  type = {article},
  doi = {10.1007/JHEP01(2016)034},
  eprint = {1511.02867},
  eprinttype = {arXiv},
  eprintclass = {hep-ph}
}

@article{CompactionGR,
  author = {Shibata, Masaru and Sasaki, Misao},
  title = {{Black hole formation in the Friedmann universe: Formulation and computation in numerical relativity}},
  journaltitle = {Phys. Rev. D},
  volume = {60},
  pages = {084002},
  year = {1999},
  type = {article},
  doi = {10.1103/PhysRevD.60.084002},
  eprint = {gr-qc/9905064},
  eprinttype = {arXiv},
  eprintclass = {gr-qc},
  url = {https://arxiv.org/abs/gr-qc/9905064}
}

@article{CovariantBispectrum,
  author = {Elliston, Joseph and Seery, David and Tavakol, Reza},
  title = {{The inflationary bispectrum with curved field-space}},
  journaltitle = {JCAP},
  volume = {11},
  pages = {060},
  year = {2012},
  type = {article},
  doi = {10.1088/1475-7516/2012/11/060},
  eprint = {1208.6011},
  eprinttype = {arXiv},
  eprintclass = {astro-ph.CO}
}

@article{CovariantStochastic,
  author = {Pinol, Lucas and Renaux-Petel, S{\'e}bastien and Tada, Yuichiro},
  title = {{A manifestly covariant theory of multifield stochastic inflation in phase space: solving the discretisation ambiguity in stochastic inflation}},
  journaltitle = {JCAP},
  volume = {04},
  pages = {048},
  year = {2021},
  type = {article},
  doi = {10.1088/1475-7516/2021/04/048},
  eprint = {2008.07497},
  eprinttype = {arXiv},
  eprintclass = {astro-ph.CO}
}

@article{CriticalPBH,
  author = {Niemeyer, Jens C. and Jedamzik, K.},
  title = {{Near-critical gravitational collapse and the initial mass function of primordial black holes}},
  journaltitle = {Phys. Rev. Lett.},
  volume = {80},
  pages = {5481--5484},
  year = {1998},
  type = {article},
  doi = {10.1103/PhysRevLett.80.5481},
  eprint = {astro-ph/9709072},
  eprinttype = {arXiv},
  eprintclass = {astro-ph},
  url = {https://arxiv.org/abs/astro-ph/9709072}
}

@article{DeltaN,
  author = {Lyth, David H. and Rodriguez, Yeinzon},
  title = {{The Inflationary prediction for primordial non-Gaussianity}},
  journaltitle = {Phys. Rev. Lett.},
  volume = {95},
  pages = {121302},
  year = {2005},
  type = {article},
  doi = {10.1103/PhysRevLett.95.121302},
  eprint = {astro-ph/0504045},
  eprinttype = {arXiv},
  eprintclass = {astro-ph},
  url = {https://arxiv.org/abs/astro-ph/0504045}
}

@article{HeavyEFT,
  author = {Achucarro, Ana and Gong, Jinn-Ouk and Hardeman, Sjoerd and Palma, Gonzalo A. and Patil, Subodh P.},
  title = {{Effective theories of single field inflation when heavy fields matter}},
  journaltitle = {JHEP},
  volume = {05},
  pages = {066},
  year = {2012},
  type = {article},
  doi = {10.1007/JHEP05(2012)066},
  eprint = {1201.6342},
  eprinttype = {arXiv},
  eprintclass = {hep-th}
}

@article{HiggsInflation,
  author = {Bezrukov, Fedor L. and Shaposhnikov, Mikhail},
  title = {{The Standard Model Higgs boson as the inflaton}},
  journaltitle = {Phys. Lett. B},
  volume = {659},
  pages = {703--706},
  year = {2008},
  type = {article},
  doi = {10.1016/j.physletb.2007.11.072},
  eprint = {0710.3755},
  eprinttype = {arXiv},
  eprintclass = {hep-th}
}

@article{HybridInflation,
  author = {Linde, Andrei D.},
  title = {{Hybrid inflation}},
  journaltitle = {Phys. Rev. D},
  volume = {49},
  pages = {748--754},
  year = {1994},
  type = {article},
  doi = {10.1103/PhysRevD.49.748},
  eprint = {astro-ph/9307002},
  eprinttype = {arXiv},
  eprintclass = {astro-ph},
  url = {https://arxiv.org/abs/astro-ph/9307002}
}

@article{Hyperinflation,
  author = {Brown, Adam R.},
  title = {{Hyperbolic Inflation}},
  journaltitle = {Phys. Rev. Lett.},
  volume = {121},
  number = {25},
  pages = {251601},
  year = {2018},
  type = {article},
  doi = {10.1103/PhysRevLett.121.251601},
  eprint = {1705.03023},
  eprinttype = {arXiv},
  eprintclass = {hep-th}
}

@article{InflectionPBH,
  author = {Garcia-Bellido, Juan and Ruiz Morales, Ester},
  title = {{Primordial black holes from single field models of inflation}},
  journaltitle = {Phys. Dark Univ.},
  volume = {18},
  pages = {47--54},
  year = {2017},
  type = {article},
  doi = {10.1016/j.dark.2017.09.007},
  eprint = {1702.03901},
  eprinttype = {arXiv},
  eprintclass = {astro-ph.CO}
}

@article{InstantonFunctional,
  author = {Sesma, Pablo},
  title = {{A functional treatment of small instanton-induced axion potentials}},
  journaltitle = {JHEP},
  volume = {03},
  pages = {026},
  year = {2025},
  type = {article},
  doi = {10.1007/JHEP03(2025)026},
  eprint = {2411.00101},
  eprinttype = {arXiv},
  eprintclass = {hep-ph}
}

@article{LISA,
  author = {Amaro-Seoane, Pau and others},
  title = {{Laser Interferometer Space Antenna}},
  journaltitle = {arXiv e-prints},
  year = {2017},
  type = {misc},
  doi = {10.48550/arXiv.1702.00786},
  eprint = {1702.00786},
  eprinttype = {arXiv},
  eprintclass = {astro-ph.IM},
  url = {https://arxiv.org/abs/1702.00786},
  note = {LISA Collaboration},
}

@article{MildWaterfall,
  author = {Clesse, S{\'e}bastien and Garc{\'\i}a-Bellido, Juan},
  title = {{Massive Primordial Black Holes from Hybrid Inflation as Dark Matter and the seeds of Galaxies}},
  journaltitle = {Phys. Rev. D},
  volume = {92},
  number = {2},
  pages = {023524},
  year = {2015},
  type = {article},
  doi = {10.1103/PhysRevD.92.023524},
  eprint = {1501.07565},
  eprinttype = {arXiv},
  eprintclass = {astro-ph.CO}
}

@article{NonGaussianCompaction,
  author = {Gow, Andrew D. and Assadullahi, Hooshyar and Jackson, Joseph H. P. and Koyama, Kazuya and Vennin, Vincent and Wands, David},
  title = {{Non-perturbative non-Gaussianity and primordial black holes}},
  journaltitle = {EPL},
  volume = {142},
  number = {4},
  pages = {49001},
  year = {2023},
  type = {article},
  doi = {10.1209/0295-5075/acd417},
  eprint = {2211.08348},
  eprinttype = {arXiv},
  eprintclass = {astro-ph.CO}
}

@article{NonperturbativeStep,
  author = {Cai, Yi-Fu and Ma, Xiao-Han and Sasaki, Misao and Wang, Dong-Gang and Zhou, Zihan},
  title = {{One small step for an inflaton, one giant leap for inflation: A novel non-Gaussian tail and primordial black holes}},
  journaltitle = {Phys. Lett. B},
  volume = {834},
  pages = {137461},
  year = {2022},
  type = {article},
  doi = {10.1016/j.physletb.2022.137461},
  eprint = {2112.13836},
  eprinttype = {arXiv},
  eprintclass = {astro-ph.CO}
}

@article{NumericalCollapse,
  author = {Musco, Ilia and Miller, John C. and Rezzolla, Luciano},
  title = {{Computations of primordial black hole formation}},
  journaltitle = {Class. Quant. Grav.},
  volume = {22},
  pages = {1405--1424},
  year = {2005},
  type = {article},
  doi = {10.1088/0264-9381/22/7/013},
  eprint = {gr-qc/0412063},
  eprinttype = {arXiv},
  eprintclass = {gr-qc},
  url = {https://arxiv.org/abs/gr-qc/0412063}
}

@article{PBHDMReview,
  author = {Green, Anne M. and Kavanagh, Bradley J.},
  title = {{Primordial Black Holes as a dark matter candidate}},
  journaltitle = {J. Phys. G},
  volume = {48},
  number = {4},
  pages = {043001},
  year = {2021},
  type = {article},
  doi = {10.1088/1361-6471/abc534},
  eprint = {2007.10722},
  eprinttype = {arXiv},
  eprintclass = {astro-ph.CO}
}

@article{PIXLIE,
  author = {Kogut, A. and Fixsen, D. J. and Chuss, D. T. and Dotson, J. and Dwek, E. and Halpern, M. and Hinshaw, G. F. and Meyer, S. M. and Moseley, S. H. and Seiffert, M. D. and Spergel, D. N. and Wollack, E. J.},
  title = {{The Primordial Inflation Explorer (PIXIE): A Nulling Polarimeter for Cosmic Microwave Background Observations}},
  journaltitle = {JCAP},
  volume = {07},
  pages = {025},
  year = {2011},
  type = {article},
  doi = {10.1088/1475-7516/2011/07/025},
  eprint = {1105.2044},
  eprinttype = {arXiv},
  eprintclass = {astro-ph.CO}
}

@article{PbhPeaks,
  author = {Yoo, Chul-Moon and Harada, Tomohiro and Garriga, Jaume and Kohri, Kazunori},
  title = {{Primordial black hole abundance from random Gaussian curvature perturbations and a local density threshold}},
  journaltitle = {PTEP},
  volume = {2018},
  number = {12},
  pages = {123E01},
  year = {2018},
  type = {article},
  doi = {10.1093/ptep/pty120},
  eprint = {1805.03946},
  eprinttype = {arXiv},
  eprintclass = {astro-ph.CO},
  note = {Correction: PTEP 2024, 049202 (2024), doi:10.1093/ptep/ptae037}
}

@article{PeakArbitrary,
  author = {Yoo, Chul-Moon and Harada, Tomohiro and Hirano, Shin'ichi and Kohri, Kazunori},
  title = {Abundance of primordial black holes in peak theory for an arbitrary power spectrum},
  journaltitle = {PTEP},
  volume = {2021},
  number = {1},
  pages = {013E02},
  year = {2021},
  type = {article},
  doi = {10.1093/ptep/ptaa155},
  eprint = {2008.02425},
  eprinttype = {arXiv},
  eprintclass = {astro-ph.CO},
  note = {Correction: PTEP 2024, 049203 (2024), doi:10.1093/ptep/ptae038}
}

@article{PeakNonGaussian,
  author = {Yoo, Chul-Moon and Gong, Jinn-Ouk and Yokoyama, Shuichiro},
  title = {{Abundance of primordial black holes with local non-Gaussianity in peak theory}},
  journaltitle = {JCAP},
  volume = {09},
  pages = {033},
  year = {2019},
  type = {article},
  doi = {10.1088/1475-7516/2019/09/033},
  eprint = {1906.06790},
  eprinttype = {arXiv},
  eprintclass = {astro-ph.CO}
}

@article{PlanckInflation,
  author = {{Planck Collaboration} and Akrami, Y. and others},
  title = {{Planck 2018 results. X. Constraints on inflation}},
  journaltitle = {Astron. Astrophys.},
  volume = {641},
  pages = {A10},
  year = {2020},
  type = {article},
  doi = {10.1051/0004-6361/201833887},
  eprint = {1807.06211},
  eprinttype = {arXiv},
  eprintclass = {astro-ph.CO}
}

@article{PrimordialPBHReview,
  author = {Sasaki, Misao and Suyama, Teruaki and Tanaka, Takahiro and Yokoyama, Shuichiro},
  title = {{Primordial black holes{\textemdash}perspectives in gravitational wave astronomy}},
  journaltitle = {Class. Quant. Grav.},
  volume = {35},
  number = {6},
  pages = {063001},
  year = {2018},
  type = {article},
  doi = {10.1088/1361-6382/aaa7b4},
  eprint = {1801.05235},
  eprinttype = {arXiv},
  eprintclass = {astro-ph.CO}
}

@article{PyTransport,
  author = {Mulryne, David J. and Ronayne, John W.},
  title = {{PyTransport: A Python package for the calculation of inflationary correlation functions}},
  journaltitle = {J. Open Source Softw.},
  volume = {3},
  number = {23},
  pages = {494},
  year = {2018},
  type = {article},
  doi = {10.21105/joss.00494},
  eprint = {1609.00381},
  eprinttype = {arXiv},
  eprintclass = {astro-ph.CO}
}

@article{QuantumTail,
  author = {Figueroa, Daniel G. and Raatikainen, Sami and Rasanen, Syksy and Tomberg, Eemeli},
  title = {{Non-Gaussian Tail of the Curvature Perturbation in Stochastic Ultraslow-Roll Inflation: Implications for Primordial Black Hole Production}},
  journaltitle = {Phys. Rev. Lett.},
  volume = {127},
  number = {10},
  pages = {101302},
  year = {2021},
  type = {article},
  doi = {10.1103/PhysRevLett.127.101302},
  eprint = {2012.06551},
  eprinttype = {arXiv},
  eprintclass = {astro-ph.CO}
}

@article{RapidTurn,
  author = {Bjorkmo, Theodor},
  title = {{Rapid-Turn Inflationary Attractors}},
  journaltitle = {Phys. Rev. Lett.},
  volume = {122},
  number = {25},
  pages = {251301},
  year = {2019},
  type = {article},
  doi = {10.1103/PhysRevLett.122.251301},
  eprint = {1902.10529},
  eprinttype = {arXiv},
  eprintclass = {hep-th}
}

@article{SasakiStewart,
  author = {Sasaki, Misao and Stewart, Ewan D.},
  title = {{A General analytic formula for the spectral index of the density perturbations produced during inflation}},
  journaltitle = {Prog. Theor. Phys.},
  volume = {95},
  pages = {71--78},
  year = {1996},
  type = {article},
  doi = {10.1143/PTP.95.71},
  eprint = {astro-ph/9507001},
  eprinttype = {arXiv},
  eprintclass = {astro-ph},
  url = {https://arxiv.org/abs/astro-ph/9507001}
}

@article{Sidetracked,
  author = {Garcia-Saenz, Sebastian and Renaux-Petel, S{\'e}bastien and Ronayne, John},
  title = {{Primordial fluctuations and non-Gaussianities in sidetracked inflation}},
  journaltitle = {JCAP},
  volume = {07},
  pages = {057},
  year = {2018},
  type = {article},
  doi = {10.1088/1475-7516/2018/07/057},
  eprint = {1804.11279},
  eprinttype = {arXiv},
  eprintclass = {astro-ph.CO}
}

@article{SteepestGrowth,
  author = {Byrnes, Christian T. and Cole, Philippa S. and Patil, Subodh P.},
  title = {{Steepest growth of the power spectrum and primordial black holes}},
  journaltitle = {JCAP},
  volume = {06},
  pages = {028},
  year = {2019},
  type = {article},
  doi = {10.1088/1475-7516/2019/06/028},
  eprint = {1811.11158},
  eprinttype = {arXiv},
  eprintclass = {astro-ph.CO}
}

@article{StochasticPBH,
  author = {Pattison, Chris and Vennin, Vincent and Assadullahi, Hooshyar and Wands, David},
  title = {{Quantum diffusion during inflation and primordial black holes}},
  journaltitle = {JCAP},
  volume = {10},
  pages = {046},
  year = {2017},
  type = {article},
  doi = {10.1088/1475-7516/2017/10/046},
  eprint = {1707.00537},
  eprinttype = {arXiv},
  eprintclass = {hep-th}
}

@article{StochasticTails,
  author = {Ezquiaga, Jose Mar{\'\i}a and Garc{\'\i}a-Bellido, Juan and Vennin, Vincent},
  title = {{The exponential tail of inflationary fluctuations: consequences for primordial black holes}},
  journaltitle = {JCAP},
  volume = {03},
  pages = {029},
  year = {2020},
  type = {article},
  doi = {10.1088/1475-7516/2020/03/029},
  eprint = {1912.05399},
  eprinttype = {arXiv},
  eprintclass = {astro-ph.CO}
}

@article{EscrivaCollapse2025,
  author = {Escriv{\`a}, Albert},
  title = {{A new approach for simulating PBH formation from generic curvature fluctuations with the Misner-Sharp formalism}},
  journaltitle = {Phys. Dark Univ.},
  volume = {50},
  pages = {102177},
  year = {2025},
  type = {article},
  doi = {10.1016/j.dark.2025.102177},
  eprint = {2504.05813},
  eprinttype = {arXiv},
  eprintclass = {astro-ph.CO}
}

@article{StolasHybrid,
  author = {Murata, Tomoaki and Tada, Yuichiro},
  title = {{STOchastic LAttice Simulation of hybrid inflation}},
  journaltitle = {JCAP},
  volume = {09},
  pages = {061},
  year = {2026},
  type = {article},
  doi = {10.1088/1475-7516/2026/09/061},
  eprint = {2603.04850},
  eprinttype = {arXiv},
  eprintclass = {astro-ph.CO}
}

@article{AxionWalls,
  author = {Dunsky, David I. and Kongsore, Marius},
  title = {{Primordial Black Holes from Axion Domain Wall Collapse}},
  journaltitle = {JHEP},
  volume = {06},
  pages = {198},
  year = {2024},
  type = {article},
  doi = {10.1007/JHEP06(2024)198},
  eprint = {2402.03426},
  eprinttype = {arXiv},
  eprintclass = {hep-ph}
}

@article{Stolas,
  author = {Mizuguchi, Yurino and Murata, Tomoaki and Tada, Yuichiro},
  title = {{STOLAS: STOchastic LAttice Simulation of cosmic inflation}},
  journaltitle = {JCAP},
  volume = {12},
  pages = {050},
  year = {2024},
  type = {article},
  doi = {10.1088/1475-7516/2024/12/050},
  eprint = {2405.10692},
  eprinttype = {arXiv},
  eprintclass = {astro-ph.CO}
}

@article{ThetaAnomaly,
  author = {Gaiotto, Davide and Kapustin, Anton and Komargodski, Zohar and Seiberg, Nathan},
  title = {{Theta, Time Reversal, and Temperature}},
  journaltitle = {JHEP},
  volume = {05},
  pages = {091},
  year = {2017},
  type = {article},
  doi = {10.1007/JHEP05(2017)091},
  eprint = {1703.00501},
  eprinttype = {arXiv},
  eprintclass = {hep-th}
}

@article{USRBreakdown,
  author = {Germani, Cristiano and Prokopec, Tomislav},
  title = {{On primordial black holes from an inflection point}},
  journaltitle = {Phys. Dark Univ.},
  volume = {18},
  pages = {6--10},
  year = {2017},
  type = {article},
  doi = {10.1016/j.dark.2017.09.001},
  eprint = {1706.04226},
  eprinttype = {arXiv},
  eprintclass = {astro-ph.CO}
}

@article{UniversalCollapse,
  author = {Escriv{\`a}, Albert and Germani, Cristiano and Sheth, Ravi K.},
  title = {{Universal threshold for primordial black hole formation}},
  journaltitle = {Phys. Rev. D},
  volume = {101},
  number = {4},
  pages = {044022},
  year = {2020},
  type = {article},
  doi = {10.1103/PhysRevD.101.044022},
  eprint = {1907.13311},
  eprinttype = {arXiv},
  eprintclass = {gr-qc}
}

@article{VernizziWands,
  author = {Vernizzi, Filippo and Wands, David},
  title = {{Non-gaussianities in two-field inflation}},
  journaltitle = {JCAP},
  volume = {05},
  pages = {019},
  year = {2006},
  type = {article},
  doi = {10.1088/1475-7516/2006/05/019},
  eprint = {astro-ph/0603799},
  eprinttype = {arXiv},
  eprintclass = {astro-ph},
  url = {https://arxiv.org/abs/astro-ph/0603799}
}

@article{WandsConservation,
  author = {Wands, David and Malik, Karim A. and Lyth, David H. and Liddle, Andrew R.},
  title = {{A New approach to the evolution of cosmological perturbations on large scales}},
  journaltitle = {Phys. Rev. D},
  volume = {62},
  pages = {043527},
  year = {2000},
  type = {article},
  doi = {10.1103/PhysRevD.62.043527},
  eprint = {astro-ph/0003278},
  eprinttype = {arXiv},
  eprintclass = {astro-ph},
  url = {https://arxiv.org/abs/astro-ph/0003278}
}

@article{StochasticCompaction2026,
  author = {Raatikainen, Sami and R{\"a}s{\"a}nen, Syksy and Tomberg, Eemeli},
  title = {Effect of stochastic kicks on primordial black hole abundance and mass via the compaction function},
  journaltitle = {JCAP},
  volume = {03},
  pages = {063},
  year = {2026},
  type = {article},
  doi = {10.1088/1475-7516/2026/03/063},
  eprint = {2510.09303},
  eprinttype = {arXiv},
  eprintclass = {astro-ph.CO},
  url = {https://arxiv.org/abs/2510.09303}
}

@article{ForestCompaction2026,
  author = {Animali, Chiara and Auclair, Pierre and Blachier, Baptiste and Tomberg, Eemeli and Vennin, Vincent},
  title = {Compaction function in stochastic inflation: a {FOREST} of type {I} and {II} primordial black holes},
  journaltitle = {JCAP},
  volume = {11},
  pages = {060},
  year = {2026},
  type = {misc},
  doi = {10.1088/1475-7516/2026/11/060},
  eprint = {2606.30087},
  eprinttype = {arXiv},
  eprintclass = {astro-ph.CO},
  url = {https://arxiv.org/abs/2606.30087}
}

@article{ReheatingReview,
  author = {Allahverdi, Rouzbeh and Brandenberger, Robert and Cyr-Racine, Francis-Yan and Mazumdar, Anupam},
  title = {Reheating in inflationary cosmology: theory and applications},
  journaltitle = {Annual Review of Nuclear and Particle Science},
  volume = {60},
  pages = {27--51},
  year = {2010},
  type = {article},
  doi = {10.1146/annurev.nucl.012809.104511},
  eprint = {1001.2600},
  eprinttype = {arXiv},
  eprintclass = {hep-th}
}

@article{DaiReheating,
  author = {Dai, Liang and Kamionkowski, Marc and Wang, Junpu},
  title = {Reheating constraints to inflationary models},
  journaltitle = {Physical Review Letters},
  volume = {113},
  pages = {041302},
  year = {2014},
  type = {article},
  doi = {10.1103/PhysRevLett.113.041302},
  eprint = {1404.6704},
  eprinttype = {arXiv},
  eprintclass = {astro-ph.CO}
}

@article{WittenTheta,
  author = {Witten, Edward},
  title = {{Theta dependence in the large N limit of four-dimensional gauge theories}},
  journaltitle = {Phys. Rev. Lett.},
  volume = {81},
  pages = {2862--2865},
  year = {1998},
  type = {article},
  doi = {10.1103/PhysRevLett.81.2862},
  eprint = {hep-th/9807109},
  eprinttype = {arXiv},
  eprintclass = {hep-th},
  url = {https://arxiv.org/abs/hep-th/9807109}
}

@article{Pi:2026uxd,
  author = {Pi, Shi and Xiong, Anxianyi},
  title = {{Superhorizon curvature perturbations in hybrid inflation revisited}},
  journaltitle = {arXiv e-prints},
  year = {2026},
  type = {article},
  doi = {10.48550/arXiv.2606.29796},
  eprint = {2606.29796},
  eprinttype = {arXiv},
  eprintclass = {astro-ph.CO},
  url = {https://arxiv.org/abs/2606.29796}
}
\endgroup
\end{document}